# Validating Gradient-Based Observation Impact in an Observation-Driven Neural Weather Model

Azadeh Gholoubi[1], Daniel Holdaway[2], Andrew Collard[2], and Daryl Kleist[2]

[1] *Axiom Consultants, in support of NOAA/National Weather Service/Office of Modeling and Development*

[2] *NOAA/National Weather Service/ Office of Modeling and Development*

Corresponding author: Azadeh Gholoubi (azadeh.gholoubi@noaa.gov)

## Key Points

- Automatic-differentiation gradients through the neural model agree with directional finite differences for all three verification metrics.
- Under fixed verification rules, gradient estimates agree in sign with combined background replacement in every evaluated cycle.
- Good combined closure does not guarantee accurate single-instrument attribution: monthly median conditional closure is 0.823–0.991.

## Abstract

Forecast sensitivity to observation impact (FSOI), developed for adjoint-based data assimilation, provides a computationally efficient attribution of forecast-error changes, but its accuracy when gradients are taken through a nonlinear neural forecast model requires separate evaluation of local gradients and finite input changes. We test FSOI against matched, realized forecast-error changes in the Observation-Centric Estimation and Learning for Outlook Trajectories (OCELOT) model using nine observing systems and three observation-space verification networks. A coverage audit selects the verification targets and their weights before any impact is computed. Across January, April, July, and October 2025, 694 network–cycle evaluations yield monthly median closure ratios of 0.974–1.017 and complete sign agreement for combined background replacement. Directional finite-difference trials support gradient accuracy for all three verification metrics at three perturbation sizes. Matched single-instrument replacement yields monthly median closure ratios of 0.823–0.991, with sign agreement of 89.5–100%. Five-point path integration places 14 of 17 diagnostic cases within closure ratios of 0.97–1.05, and seventeen points bring all twelve re-evaluated cases to 0.998–1.001, identifying path quadrature error as the source of the tested discrepancy. Conventional sources have the largest pooled attributions under the baseline sampling and verification design, while satellite contributions are smaller and depend on the verification network. Bootstrap intervals indicate beneficial mean impacts for 24 of 27 source–network combinations. Channel diagnostics reveal compensating contributions within beneficial instruments. These results support FSOI as a conditional diagnostic for model evaluation and experiment design, while distinguishing combined attribution, individual-instrument replacement, and structural data denial.

## Plain Language Summary

Weather forecasts use measurements from satellites, weather balloons, aircraft, and surface stations. Understanding how a forecasting model uses these measurements can help identify opportunities for improvement. We assess a method that traces changes in forecast error back to the observations supplied to a neural weather model. We first define how forecast error will be measured and keep those rules fixed. We then compare the estimated effects with changes obtained by replacing observations with predictions from an earlier forecast. Across sampled months, the method consistently identifies whether replacing all observation increments together increases or decreases error. Estimates for individual instruments are less accurate, and additional calculations help explain some of the differences. Conventional observations have the largest impacts under the measures considered here. Satellite contributions are smaller, and individual channels can help one predicted quantity while worsening another. These results identify useful targets for further experiments.

## 1 Introduction

The contribution of an observing system to weather prediction depends on how its measurements influence the subsequent forecast. Forecast sensitivity to observation impact (FSOI) relates a change in a specified forecast-error metric to the observations used by the prediction system. Adjoint-based formulations support monitoring of observing networks, quality control, and the assessment of data usage in numerical weather prediction (Baker & Daley, 2000; Langland & Baker, 2004; Zhu & Gelaro, 2008; Cardinali, 2009; Lorenc & Marriott, 2014). Ensemble formulations provide the same diagnostic without an adjoint model (Liu & Kalnay, 2008; Kalnay et al., 2012), adjoint- and ensemble-derived sensitivities have been compared directly (Ancell & Hakim, 2007), and ensemble impact estimates have been used for proactive quality control (Hotta et al., 2017; Chen & Kalnay, 2020). Their interpretation depends on the forecast-error measure, the reference state, the forecast length, and the approximation used to connect local sensitivities to finite changes (Errico, 2007; Gelaro & Zhu, 2009; Necker et al., 2018; Privé et al., 2021).

Machine-learning models trained on reanalyses now rival physics-based systems in medium-range forecasting (Keisler, 2022; Lam et al., 2023; Lang et al., 2024; Price et al., 2025), and a newer class of models forecasts directly from observations without a data-assimilation analysis (Alexe et al., 2024; McNally et al., 2024; Allen et al., 2025). Observation-driven neural forecasting provides a setting in which these diagnostics can be evaluated without a separately implemented tangent-linear or adjoint model. Reverse-mode automatic differentiation computes the required vector–Jacobian products through the prediction model (Baydin et al., 2018); the same differentiability has been exploited for variational data assimilation with machine-learning models (Tian et al., 2024; Solvik et al., 2025). Accurate derivatives, however, do not guarantee accurate attribution of a finite observation increment: sensitivity can vary substantially between the reference and control inputs.

Laloyaux et al. (2025) applied data-assimilation diagnostics, including FSOI, to the direct-observation prediction model GraphDOP (Alexe et al., 2024), using them to interpret what the model has learned. There the forecast-error metric is chosen to suit each question, ranging from a global wind score to a single variable, level, or region, and the sensitivities are interpreted directly rather than compared with realized forecast-error changes. The present study addresses a different question: whether gradient-based attribution is quantitatively accurate in an observation-driven model, and under what conditions. It is evaluated in OCELOT, an independent graph–transformer model that predicts future observations from heterogeneous historical observations (Gholoubi et al., 2026). To our knowledge, this is the first comparison of gradient-based observation impact in a neural forecast model with matched, realized forecast-error changes, both for all observations together and for individual instruments.

Answering that question requires fixed verification rules. The target variables, pressure levels, spatial coverage, and weights all define the quantity being attributed, so allowing them to change from cycle to cycle would confound changes in observation impact with changes in the objective. We therefore select target groups through a coverage audit and fix their weighting rules before examining any impact, holding one definition per verification network across all four months. Verifying reports and eligible cells still vary between cycles, and the networks remain physically different.

Against those fixed verification rules we examine whether automatic-differentiation gradients agree with finite differences, how accurately two-endpoint attribution reproduces matched forecast-error changes when all sources are replaced together and one instrument at a time, and how the diagnosed effects vary by instrument, channel, verification network, and location. Additional experiments resolve sensitivity along the increment path and compare replacing observation increments with removing an instrument's graph representation. A July experiment with independent row samples and altered sampling caps tests how the satellite totals depend on source sampling. Figure 1 summarizes the evaluation design. Throughout, observation impact is interpreted as a property of the specified model, reference input, and verification metric.

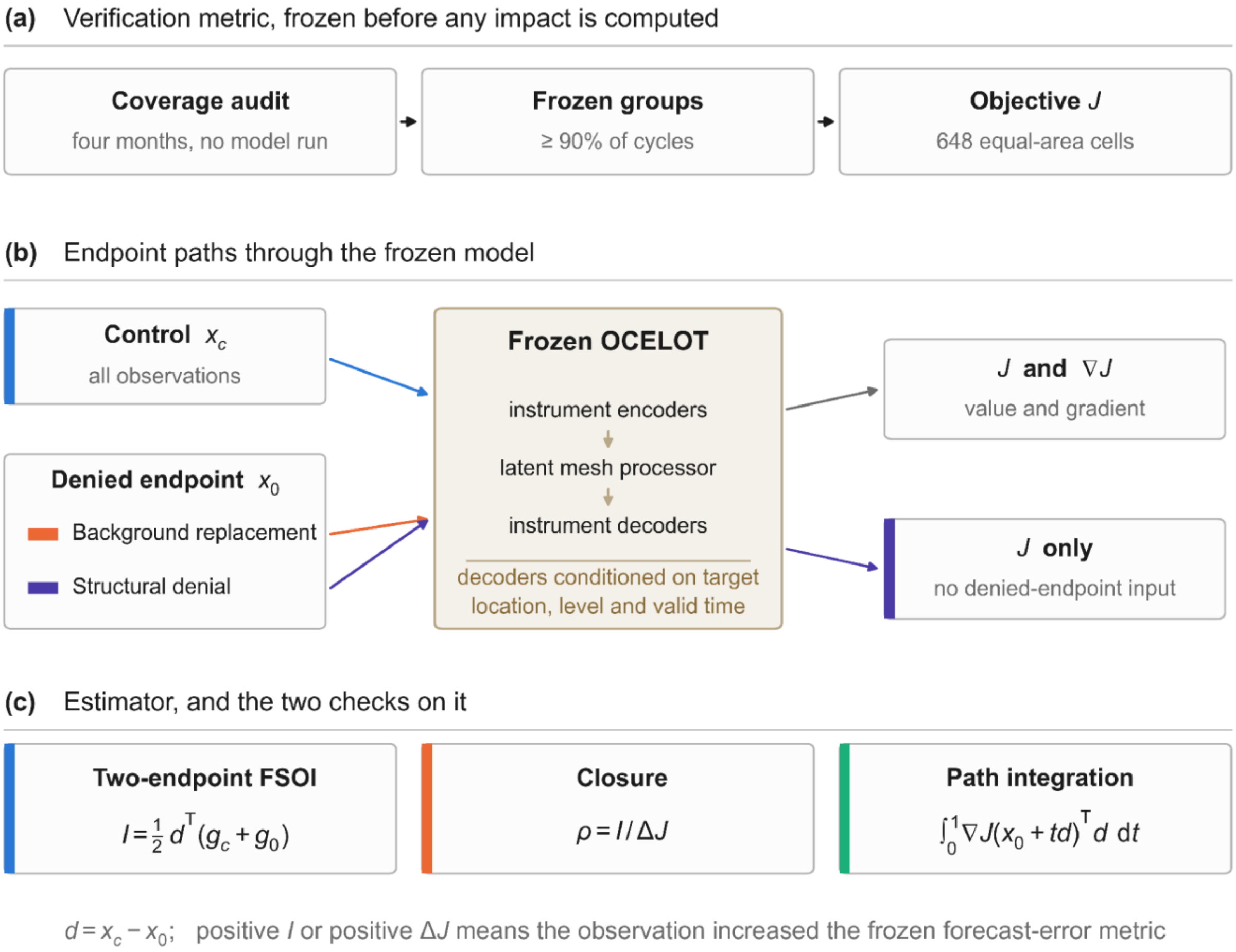

Figure 1. Evaluation framework. (a) A coverage audit selects the retained variable–level groups and their weights before impact evaluation. (b) Background replacement retains the graph while changing input values; structural denial removes the source nodes and encoder edges. Each verification network has its own fixed verification rules. (c) Endpoint-gradient attribution is assessed against matched realized changes and, in selected cases, integration along the path. Local gradient checks are performed separately using directional finite differences.

# 2 Data and Methods

## 2.1 Forecast Model and Observing Systems

OCELOT uses instrument-specific graph-attention encoders to map observations and metadata to a global icosahedral mesh with 40,962 nodes. A sliding-window transformer with graph-based spatial mixing advances the latent state, and instrument-specific decoders generate forecasts at requested locations and times (Gholoubi et al., 2026). The model was trained on observations from 2015 to 2023, selected using 2024 validation data, and evaluated on 2025 observations. All calculations use the frozen v1.0 baseline checkpoint, with model parameters held fixed.

Nine observing systems are included: radiosondes with temperature, dewpoint temperature, and zonal and meridional wind; aircraft with temperature and both wind components; surface observations with mean sea-level pressure, temperature, dewpoint temperature, and both wind components; the Advanced Technology Microwave Sounder (ATMS; 22 channels); the Advanced Microwave Sounding Unit-A (AMSU-A; 15); the Special Sensor Microwave Imager/Sounder (SSMIS; 24); the Advanced Scatterometer (ASCAT; 3); the Advanced Very High Resolution Radiometer (AVHRR; 3); and Spinning Enhanced Visible and Infrared Imager all-sky radiances (SEVIRI ASR; 8).

Satellite observations are normalized using training statistics. Missing satellite channel values are represented by normalized zero and recorded in an input-channel mask. Conventional observations are normalized, clipped to the valid range, and assigned the conventional missing-value sentinel. Endpoint construction preserves the locations and metadata required by the trained model. In particular, background decoding includes pressure conditioning for radiosonde and aircraft targets and valid-time conditioning for every observing system.

The seasonal evaluation comprises January, April, July, and October 2025 for each of three verification networks (aircraft, radiosonde, and surface observations). These yield 694 scored network–cycle evaluations at a 12 h forecast lead (Table 1), drawn from 234 distinct forecast initialization times. In each month, initialization times were requested every 12 h from 12 UTC on the first day to 00 UTC on the last day, giving 60 attempted cycles in January, July, and October and 58 in April: 238 per network and 714 in total. The first-of-month cycle is excluded because its background comes from the series' opening window, which precedes the observations extracted for the month and is therefore incomplete. Removing it from each month leaves 234 initialization times. The 694 evaluations are therefore not independent forecasts.

Table 1. Verification groups and scored seasonal evaluations. Counts are scored network–cycle evaluations, of 714 attempted; section 2.3 gives the exclusions. Networks share forecast initialization times. $T$ and $T_d$ denote temperature and dewpoint temperature, and $u$ and $v$ denote zonal and meridional wind.

| Network | Retained groups and levels | Jan | Apr | Jul | Oct | Total |
| --- | --- | --- | --- | --- | --- | --- |
| Aircraft | 27 groups; $T$, $u$, $v$ at nine levels, 1000–200 hPa | 58 | 57 | 59 | 58 | 232 |
| Radiosonde | 55 groups; $T$, $u$, $v$ at 16 levels, 1000–10 hPa; dewpoint at seven, 1000–300 hPa | 58 | 55 | 58 | 57 | 228 |
| Surface | Five variables; pressure, temperature, dewpoint, $u$, $v$ | 59 | 57 | 59 | 59 | 234 |
| All networks | 12 evaluation series | 175 | 169 | 176 | 174 | 694 |

Eligibility requires at least two valid observations per cell, three eligible cells per group, and 10 observations in eligible cells. Group membership is fixed from the coverage audit; eligible cells may differ between cycles.

## 2.2 Attribution Between Defined Input Endpoints

Let $x_c$ denote the control input, the current-observation input: the observations of every observing system present in the 12 h input window of the cycle being evaluated, with their values, locations, times, metadata, and masks exactly as supplied to the model in the verified forecast. Let $x_0$ denote a reference input defined on the same graph, with the same metadata and masks, which differs from the control input only in the values of the intervened components. Reference values come from the background forecast: a 12 h OCELOT forecast initialized from the preceding 12 h observation window and decoded at the location, time, and metadata of each current input observation (section 2.1), so that every replaced value has a co-located counterpart and no spatial or temporal interpolation is required. For combined background replacement, eligible current observations of every observing system are replaced by their background forecast values. In every intervention, entries flagged as missing keep their control values, so the two endpoints differ only on valid entries. For a conditional intervention, only the selected source components are replaced, namely the valid channel values of one instrument’s rows (for capped satellite instruments, only the sampled rows of section 2.4), and all other inputs retain their control values. Table 2 summarizes these terms and their relation to conventional data assimilation. Define the increment

$$d = x_c - x_0 \tag{1}$$

and let $J(x)$ denote the forecast-error metric obtained by propagating input $x$ to the common verification time. Along the straight path between the reference and control inputs, the exact endpoint difference is

$$\Delta J = J(x_c) - J(x_0) = \int_0^1 \nabla J(x_0 + td)^T d \, dt \tag{2}$$

under the regularity conditions required for the line integral. Here $t$ parameterizes the straight path from the reference input at $t = 0$ to the control input at $t = 1$, so $x_0 + td$ is the input at position $t$ along it. The gradient $\nabla J$ is taken with respect to the observation input vector and is computed through the frozen model by reverse-mode automatic differentiation, so $\nabla J(x_0 + td)^T d$ is the directional derivative of $J$ along the increment at that point. This identity is also the basis of integrated-gradients attribution (Sundararajan et al., 2017), which, unlike sampling-based feature attribution (Lundberg & Lee, 2017), follows an explicit path between two inputs. The two-endpoint estimate applies trapezoidal quadrature to the integral and assigns observation component $i$, one channel value of one observation row, the contribution

$$I_i = \frac{1}{2} d_i (g_{c,i} + g_{0,i}), \; g_c = \nabla J(x_c), \; g_0 = \nabla J(x_0) \tag{3}$$

where $g_c$ and $g_0$ are these gradients at the control and reference endpoints. A negative contribution indicates a reduction in forecast error along the specified increment; a positive contribution indicates an increase. Its magnitude depends jointly on the increment and the endpoint-averaged sensitivity, while its sign depends on their alignment.

Let $S$ contain the valid components changed between the two endpoints. The summed attribution and its closure ratio are

$$I_S = \sum_{i \in S} I_i \approx \Delta J \tag{4}$$

$$\rho_S = \frac{I_S}{\Delta J} \tag{5}$$

A ratio near one indicates agreement between the estimated and realized changes. For a single-source intervention, both endpoint gradients must correspond to that intervention. Summing one instrument’s contributions from a path on which every source changes does not, in general, equal the effect of replacing that instrument alone. Near-zero realized changes can also make the ratio unstable even when the absolute discrepancy is small.

In adjoint-based FSOI (Langland & Baker, 2004; Gelaro & Zhu, 2009), the two endpoints are forecasts started from the analysis and from the background, and the analysis increment is mapped back to the observations through the adjoint of the assimilation gain, so that impacts are assigned to innovations. OCELOT has no analysis step. Observations are model inputs, so the increment $d$ is itself an observation-minus-background difference, and the endpoint gradients are taken directly with respect to the observation inputs; equation (3) applies the same trapezoidal estimate to that input increment. Three questions are kept separate in what follows: the numerical accuracy of the derivatives and of the quadrature (sections 2.5 and 3.1–3.3), the interpretation of the replacement experiment that defines $\Delta J$ (sections 2.7 and 3.8), and the allocation of $\Delta J$ among inputs, which depends on the reference input and the path.

For selected diagnostic cases, we evaluate gradients at five equally spaced path positions. With $f(t)$ denoting the directional derivative along the increment, composite Simpson quadrature gives

$$I_{path} = \frac{f(0) + 4f(¼) + 2f(½) + 4f(¾) + f(1)}{12}, \; f(t) = \nabla J(x_0 + td)^T d \tag{6}$$

This uses three interior gradient evaluations in addition to the two endpoints. It can reduce quadrature error when the path is sufficiently resolved, but five points do not guarantee convergence. The comparison is a diagnostic of variation in sensitivity along the path, rather than a separate attribution principle.

Observation windows are 12 h long and half-open, and each cycle is labeled by its initialization time T. The control input contains the observations in [T − 12 h, T), and verification uses those in [T, T + 12 h). The background is the forecast initialized at T − 12 h from the observations in [T − 24 h, T − 12 h), decoded at the location, time, and metadata of each control observation. For the cycle initialized at 12 UTC on 4 July 2025, for example, the control window is 00–12 UTC on 4 July, the background comes from observations between 12 UTC on 3 July and 00 UTC on 4 July, and verification spans 12 UTC on 4 July to 00 UTC on 5 July. The background is computed once and detached from the computational graph, so x0 is a fixed input and no derivative passes through the forecast that produced it; model parameters, verification targets, weights, and verifying observations are also held fixed.

Table 2. Terminology for attribution endpoints and interventions. The correspondence with conventional data assimilation (DA) is approximate: OCELOT forms no analysis state, and all quantities are defined in observation space.

| Term | Definition in this study | Relation to conventional DA |
| --- | --- | --- |
| Control input, $x_c$ | Observation values of every source in the current 12 h input window, with their locations, times, metadata, and masks, as used in the verified forecast. | Occupies the position of the analysis endpoint in FSOI; no analysis is formed. |
| Background forecast | 12 h OCELOT forecast from the preceding 12 h observation window, decoded at the location, time, and metadata of each current input observation. | Background mapped to observation space, comparable to $H(x_b)$. |
| Reference input, $x_0$ | Control input with the intervened components set to their background values, entries flagged as missing keeping their control values; same graph, metadata, and masks. | Starting endpoint of the attribution path; coincides with the background only on the replaced components. |
| Observation increment, $d = x_c - x_0$ | Nonzero only on intervened components; equal to observation minus background on valid entries (equation 1) and zero on entries flagged as missing. | Analogous to the innovation $y - H(x_b)$; not an analysis increment. |
| Realized change, $\Delta J = J(x_c) - J(x_0)$ | Change in the fixed verification metric from two forward evaluations; negative when the observations reduce forecast error. | Data-denial estimate for the same intervention. |
| Observation impact, $I_i$ | Gradient-based estimate of the contribution of component i to $\Delta J$ (equation 3); summed over components in equation (4). | FSOI, with gradients from automatic differentiation rather than an adjoint model. |
| Combined background replacement | Valid components of all sources replaced together; contributions decomposed by source along one shared path. | Total observation impact partitioned among observing systems. |
| Conditional replacement | Valid components of one instrument replaced; all other inputs keep their control values. | Single-instrument data denial with background substitution. |
| Structural denial | Input nodes and encoder edges of one instrument removed; the graph changes, so no continuous input path or gradient attribution exists. | Closest analogue of an observing-system experiment. |

## 2.3 Verification Networks and Fixed Verification Rules

Each verification network has its own normalized mean-squared-error metric. The globe is divided into 648 equal-area cells using 36 uniform longitude intervals and 18 uniform intervals in the sine of latitude. Within each retained variable–level group, squared errors are averaged within eligible cells and then equally across those cells. Levels receive equal weight within a variable, and variables receive equal total weight. The metric can be written as

$$J(x) = \frac{1}{|V|}\sum_{v \in V}\frac{1}{|L_v|}\sum_{l \in L_v}\frac{1}{|C_{vl}|}\sum_{c \in C_{vl}}\frac{1}{|O_{vlc}|}\sum_{j \in O_{vlc}}[\hat{y}_j(x) - y_j]^2 \tag{7}$$

where $V$ is the retained variable set, $L_v$ is the retained level set for variable $v$, $C_{vl}$ is the set of eligible cells for that group in a cycle, and $O_{vlc}$ is the valid target set in cell $c$. The model forecast for target $j$ given input $x$ is $\hat{y}_j(x)$, $y_j$ is the verifying observation, and $|\cdot|$ denotes the number of elements in a set. Forecasts and verifying values are expressed in the training-normalized units. For surface variables, the level sum contains one element. This construction prevents densely sampled cells or levels from dominating solely through their observation counts.

Eligibility is evaluated for each variable–level group in each cycle, using only the verifying observations. An observation is valid if three conditions hold: the stored target mask marks it valid, its value is finite, and its latitude and longitude are finite. Upper-air reports are assigned to a standard pressure level by the level index stored with each report. A cell is eligible if it contains at least two valid observations of the group. A group is eligible if it has at least three eligible cells, containing at least 10 valid observations in total. Observations in cells with a single report do not count toward this threshold and are not scored. A coverage audit applied these criteria to every cycle of the four months. A group was retained if it was present in every audit run and eligible in at least 90% of attempted cycles in each of the six audit periods covering the four months. Radiosonde dewpoint was additionally restricted to pressures of 300 hPa and greater, as described below. A cycle is scored only if every retained group is eligible; otherwise the whole cycle is excluded, and groups are never dropped or reweighted from cycle to cycle. Of 714 attempted network–cycle evaluations, 694 are scored; nine fail the coverage criteria and eleven are first-of-month cycles (section 2.1; Table S1). The signal threshold used for ratio statistics is ten times the largest repeated-control difference within the corresponding evaluation series, subject to a floor of $10^{-12}$ (section 3.1). The combined weights sum to one, and the sum is accumulated in double precision. Because the weights depend only on the verifying observations, one set of targets and weights is built per cycle. That same set is reused for both endpoints and for every finite-difference and path evaluation within the cycle. Group membership and weighting rules are therefore fixed, while the eligible cells within a group can vary between cycles.

The retained groups are listed in Table 1. Radiosonde dewpoint is restricted to pressures of 300 hPa and greater because humidity reports above that level are not quality-controlled in the audited data, so their quality cannot be established.

At 150 hPa, aircraft group eligibility is only 9–33% of cycles, and still higher levels fail the coverage requirement. At pressures greater than 300 hPa, aircraft targets occupy approximately 50–68 of the 648 cells, compared with 150–165 cells at 200–250 hPa. The lower-altitude aircraft metric therefore emphasizes ascent and descent near major airports, predominantly in North America, Europe, and East Asia. It is not a uniformly sampled global upper-air score.

Geographic weighting is defined through the equal-area cells, which give a spatially balanced score over occupied eligible cells; it does not reconstruct errors in unsampled regions.

## 2.4 Source Sampling and Population Expansion

Background decoding is capped for high-volume sources to control memory use. Conventional networks are evaluated as censuses. The sampling unit is an observation row, comprising one report at a location and time together with its channels. Rows are sampled without replacement within $10° \times 10°$ latitude–longitude strata, using approximately proportional allocation. Integer allocations and small strata can produce unequal inclusion probabilities, which are recorded for each sampled row.

For sampled row r, let $A_r$ be the sum of its valid channel contributions and $\pi_r$ its inclusion probability, and let s denote the set of sampled rows. The Horvitz–Thompson (inverse-probability-weighted) total, written with a hat, is

$$\hat{\mathrm{I}}_{HT} = \sum_{r \in s} \frac{A_r}{\pi_r} \tag{8}$$

with the corresponding channel total obtained by restricting $A_r$ to that channel (Horvitz & Thompson, 1952). Matched closure tests use unexpanded contributions on exactly the rows changed between their endpoints. Because the sampled rows also define the reference endpoint, this total summarizes the sampled replacement path rather than estimating a fixed population total; its sensitivity to the sample and to the sampling cap is assessed in section 3.7.

Entries flagged as missing contribute zero. Section 3.7 compares the Horvitz–Thompson channel totals with raw sampled totals, uniform N/n expansion, and per-valid-value means as a ranking sensitivity test; these summaries have different estimands and are not interchangeable. The geographic maps in Figure S4 sum the sampled contributions without expansion.

## 2.5 Numerical Gradient Checks

Centered finite differences first compare a perturbation of a single eligible input component with the corresponding automatic-differentiation derivative:

$$D_{FD,i} = \frac{J(x + \varepsilon e_i) - J(x - \varepsilon e_i)}{2\varepsilon} \approx D_{AD,i} = [\nabla J(x)]_i \tag{9}$$

Here $e_i$ is the unit vector for component i and $\varepsilon = 0.01$ in normalized input units. All 320 attempted scalar checks produced changes below the resolution of the float32 loss calculation and were classified as unresolved. An unresolved finite difference provides no assessment of gradient correctness.

Directional tests instead perturb the instrument input tensor along a Rademacher vector v, with independently drawn entries of +1 or −1. They compare

$$D_{FD,v} = \frac{J(x + \varepsilon v) - J(x - \varepsilon v)}{2\varepsilon} \approx D_{AD,v} = \nabla J(x)^T v \tag{10}$$

Directional derivatives were evaluated for forecasts initialized at 12 UTC on 1 July and 00 UTC on 2 July 2025 using the fixed radiosonde verification metric described in section 2.3, with the same 55 variable–level groups, eligibility thresholds, and weighting rules as the seasonal evaluation. For each source instrument present in a cycle, five Rademacher directions were generated using a fixed seed per cycle. Each direction perturbed the entries that enter the attribution sums, the valid observation values of the instrument’s input tensor, by $\varepsilon = 0.01$ in training-normalized units. Location, time, viewing geometry, and other metadata remained unchanged. Verification targets and weights were fixed to those of the unperturbed cycle, and J was accumulated in double precision. The automatic-differentiation estimate was compared with the centered finite difference. Agreement was quantified by the relative error and the Pearson correlation across the five directions. An instrument–cycle combination passed if the correlation was at least 0.99, the mean relative error was below 0.05, and the gradient-based signal measure exceeded twice the float32 spacing at J. The smallest value of this signal measure was approximately $1.4 \times 10^4$ float32 spacing units.

The same check was repeated for the aircraft and surface metrics, which the seasonal evaluation also uses, on consecutive cycles of 9–12 July 2025: three scored cycles for the aircraft and surface metrics and two for the radiosonde metric, the remainder failing the coverage criteria. Each metric was tested at three perturbation sizes, $\varepsilon = 0.003$, 0.01 and 0.03, with directions restricted, as above, to the entries that enter the attribution sums. The design gives 1080 trials across nine source instruments, three metrics, and three perturbation sizes (Table S3). Because a random direction can yield a directional derivative near zero, agreement is also reported relative to the root-mean-square directional derivative of the same instrument–cycle combination, a measure insensitive to that denominator.

On a single NVIDIA H100 GPU in single precision, a two-endpoint attribution takes about 0.8 s per cycle, and five- and seventeen-point paths take about 2 and 7 s, with peak GPU memory below 30 GiB. Combined attribution takes about 4 s under surface and 34 s under radiosonde verification, because it uses one backward pass per verification level and variable, and background generation takes about 15 s (Table S11).

## 2.6 Aggregation and Uncertainty

Innovation diagnostics describe observation–background separation in normalized training units. For M valid scalar increment components $d_m$, the signed mean and root-mean-square amplitude are

$$\bar{d} = \frac{1}{M}\sum_{m=1}^{M} d_m, \quad d_{rms} = \left[\frac{1}{M}\sum_{m=1}^{M} {d_m}^2\right]^{\frac{1}{2}} \tag{11}$$

The mean measures systematic displacement and the root-mean-square amplitude combines bias and spread. A value of one corresponds to one training-normalization standard deviation for the corresponding component. Dynamic-range-normalized background errors provide an additional descriptive diagnostic in Table S2.

Instrument contributions are normalized by each cycle’s control error before averaging. Cycles receive equal weight within a month, months receive equal weight within a verification network, and networks receive equal weight in pooled summaries. Equal weighting gives each sampled season and each verification objective the same influence regardless of its number of scored cycles; because cycle counts differ by at most three between months within a network (Table 1), it differs little from weighting every cycle equally. The networks verify different variables, levels, and locations, so the pooled value is a convention for ranking sources across objectives rather than a physically homogeneous error measure, and network-specific values are reported alongside it (Table 4). For conventional sources, a cross-network summary excludes verification against the same observing network. Satellite cross-network summaries retain all three conventional verification networks. This reduces the influence of diagonal source–target terms but still compares averages with different target compositions.

Uncertainty is summarized with 5000 bootstrap replicates and pointwise 95% percentile intervals. Because consecutive 12 h cycles are serially correlated, the reported intervals come from a circular block bootstrap (Künsch, 1989) with blocks of ten consecutive scored cycles, nominally five days, a length comparable with synoptic persistence. For each source–verification combination, blocks are drawn from the ordered sequence of scored cycles within each month, so excluded cycles close up rather than leaving gaps and no block spans a month boundary; a block therefore spans more than five calendar days where cycles are missing. The four monthly means are then averaged with equal weight, and each source–network combination is resampled separately. A source–network mean is described as beneficial or detrimental when its interval excludes zero, and inconclusive otherwise. Sensitivity to the resampling scheme was assessed by repeating the calculation with independent cycles and with 2, 3, and 7 day blocks: the classification is unchanged with 3 and 7 day blocks, whereas independent cycles and 2 day blocks also classify the two inconclusive means as beneficial. For the structural-denial comparison in section 3.8, the same cycles are drawn for both interventions, and the interval is taken for the ratio of the two resampled means. These intervals quantify sampling variation conditional on the selected months, metric, and checkpoint. They do not include uncertainty from retraining or from changes in verification design. The 27 source–network intervals are pointwise and carry no multiplicity adjustment.

## 2.7 Matched Replacement and Structural Denial

Background replacement changes valid observation values to their model-background estimates while retaining nodes, locations, metadata, masks, and graph connectivity. The seasonal combined evaluation, the matched single-instrument experiments, the path integrations, and the replacement arm of the structural-denial comparison all use this valid-entry endpoint (section 2.2). For the selected source, $x_0$ is the replaced input and the realized effect is $J(x_c) - J(x_0)$. Positive values mean that replacement lowers error and that the removed increment was detrimental. The corresponding FSOI calculation uses the gradients at these same endpoints, the same target groups and weights, and no population expansion.

Matched background-replacement experiments were conducted for aircraft, ATMS, and AMSU-A in each of the four months under radiosonde verification, and for SEVIRI ASR under surface verification. Each experiment used the verification network, fixed verification rules, and eligible cycles of the corresponding seasonal FSOI evaluation, with comparisons restricted to cycles containing observations from the replaced instrument. The aircraft and ATMS series each comprised 228 cycles. AMSU-A contributed 227 cycles, one fewer because it reported no observations in the input window of one July cycle, where its replacement is undefined; the three radiosonde-verified series therefore comprise 683 instrument–cycle evaluations in total. The SEVIRI ASR series contributed 230 surface-verified instrument–cycle evaluations, four fewer than the 234 surface-verified cycles because SEVIRI ASR reported no observations in the final cycle of each month. SEVIRI sampling covered approximately 83–91% of the 33,000–36,000 available rows per cycle. These experiments quantify conditional forecast-error changes under the fixed model.

Structural denial removes an instrument’s input nodes and encoder edges, matching the pipeline representation of an absent instrument; it is the closest analogue here of a conventional observing-system experiment (Bouttier & Kelly, 2001; Gelaro & Zhu, 2009). It changes the graph rather than defining the continuous input-value path in equation (2), so the comparison uses its realized forecast-error change without a denied-input gradient attribution. Aircraft structural denial is evaluated over July; aircraft is a census source, allowing comparison with background replacement on the same reports.

Path integration uses five ATMS cycles distributed through July under radiosonde verification and three SEVIRI ASR cycles in each of the four months under surface verification. The 17 cases provide a diagnostic comparison of two-endpoint and five-point quadrature.

# 3 Results

## 3.1 Numerical Agreement of Directional Derivatives

All 17 instrument–cycle combinations, eight source instruments at 12 UTC on 1 July (SSMIS reported no observations in that window) and nine at 00 UTC on 2 July, comprising 85 directional trials, met all three acceptance criteria of section 2.5: a correlation of at least 0.99, a mean relative error below 0.05, and a signal measure exceeding twice the float32 spacing at J. Instrument-level median relative errors ranged from $2.1 \times 10^{-4}$ for surface observations to $1.3 \times 10^{-3}$ for SEVIRI ASR; the largest individual-trial error was $1.9 \times 10^{-2}$ for aircraft observations, and all correlations were at least 0.999998. These results support the numerical accuracy of local directional derivatives of the radiosonde metric for the tested cycles.

The coverage runs give the same picture for the other two verification metrics. At $\varepsilon = 0.003$ and 0.01, the median error relative to the root-mean-square directional derivative is $3 \times 10^{-4}$ to $7 \times 10^{-4}$ for every metric, and the regression slope of the finite difference on the automatic-differentiation estimate is 0.9998–1.0000. At $\varepsilon = 0.03$ the median error rises about fourfold and the slope falls to 0.9985–0.9990, consistent with truncation error growing with step size. Of the 1080 trials, 20 have a relative error above 0.05, mostly where the directional derivative is near zero; on the scale-free measure, the largest error is 1.9% at $\varepsilon = 0.003$ or 0.01 and 14% at $\varepsilon = 0.03$ (Table S3). Accuracy along finite intervention paths is tested separately (sections 3.2 and 3.3).

The largest repeated-control discrepancy is $4.9 \times 10^{-9}$ across the combined evaluations and $8.0 \times 10^{-9}$ across the matched single-instrument evaluations; each series has a signal threshold of ten times its own value (section 2.3).

## 3.2 Combined and Conditional Finite Change Closure

Combined background replacement compares the sum of unexpanded contributions over all sources with the realized error difference between the same two endpoints; for capped satellite instruments, both sides cover only the sampled rows. All 694 network–cycle evaluations exceed the signal threshold and agree in sign. Across the four monthly summaries, median closure ratios range from 0.974 to 0.989 for aircraft verification, 0.995 to 1.017 for radiosonde verification, and 0.982 to 1.012 for surface verification (Figure 2a; Table S4). Monthly median relative closure errors are 1.6–2.8%, 2.7–3.5%, and 2.2–2.9%, respectively. At cycle level, the median relative error is 2.7%, the 90th percentile 7.4%, and the largest 48% (Figure S1).

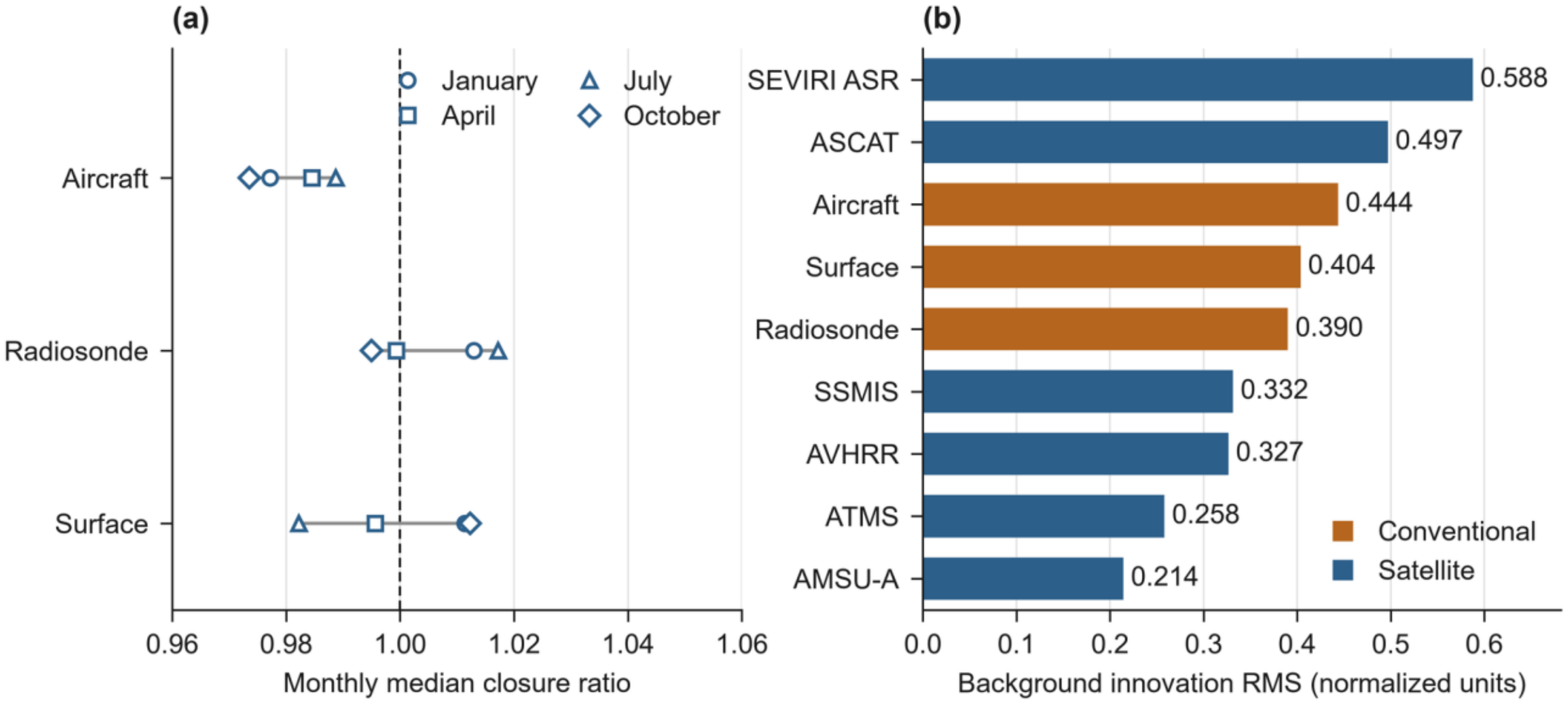

Figure 2. Combined-closure and innovation summaries. (a) Points mark the monthly median closure ratio of each verification network in January, April, July, and October, and the segment spans their range; the segments are not confidence intervals or ranges of individual-cycle values. Estimated and realized error changes agree in sign in all 694 network–cycle evaluations. Cycle-level relative closure errors are shown in Figure S1. (b) Median innovation root-mean-square amplitudes over channels, cycles, and evaluation series, in normalized training units. Numerical summaries are in Table S4 for panel (a) and Table S2 for panel (b).

Conditional single-instrument replacement has weaker closure (Table 3). Monthly median ratios are 0.979–0.991 for aircraft, 0.931–0.962 for ATMS, and 0.899–0.968 for AMSU-A under radiosonde verification, and 0.823–0.947 for SEVIRI ASR under surface verification. Sign agreement is 100% for aircraft and ranges from 89.5% to 100% for the satellite experiments. All 16 instrument–month median ratios are below one, indicating median underestimation of the corresponding finite-change magnitude. The cycle-level spread is much wider than for combined replacement: the median relative error is 8.4%, the 90th percentile 51%, and 28 of 913 instrument–cycle comparisons disagree in sign, against none of the 694 combined evaluations (Figure S1).

Table 3. Matched single-instrument background replacement. Closure ranges and sign-agreement ranges summarize the four months. Realized $\Delta J$ is control error minus replacement error. Its units differ between verification metrics.

| Source | Verification | Monthly median closure | Sign agreement | Monthly mean $\Delta J$ |
| --- | --- | --- | --- | --- |
| Aircraft | radiosonde | 0.979 – 0.991 | 100% | −0.019 to −0.034 |
| ATMS | radiosonde | 0.931 – 0.962 | 94.8 – 100% | −0.0008 to +0.0005 |
| AMSU-A | radiosonde | 0.899 – 0.968 | 89.5 – 100% | −0.0006 to +0.0009 |
| SEVIRI ASR | surface | 0.823 – 0.947 | 91.1 – 100% | +0.0006 to +0.0016 |

Mean aircraft changes are more than ten times larger than satellite changes, which can vary in sign by month (Table 3). The conditional ATMS and AMSU-A monthly mean changes can reverse sign even though their pooled combined-path attributions are beneficial; the endpoints, paths, and aggregation differ.

## 3.3 Diagnostic Integration Along the Increment Path

Path integration was evaluated for 17 cycles fixed in advance by index: every fifth day from 4 to 24 July for ATMS under radiosonde verification (5 cycles), and the fourth, ninth, and fourteenth of each month for SEVIRI ASR under surface verification (12 cycles). No closure result was examined before selection. Every realized change exceeds its signal threshold by more than three orders of magnitude (Table S5).

Two-endpoint closure ratios span −1.99 to 3.10. Five-point Simpson integration places 14 cases between 0.97 and 1.05 (Figure 3). In 16 cases, the absolute residual $|I - \Delta J|$ decreases by 91.1–99.6%. The five ATMS cases improve from 0.949–1.096 to 0.998–1.000. In one SEVIRI case, the two-endpoint estimate has the wrong sign, with a ratio of −1.99; the five-point estimate restores the sign and yields 1.12.

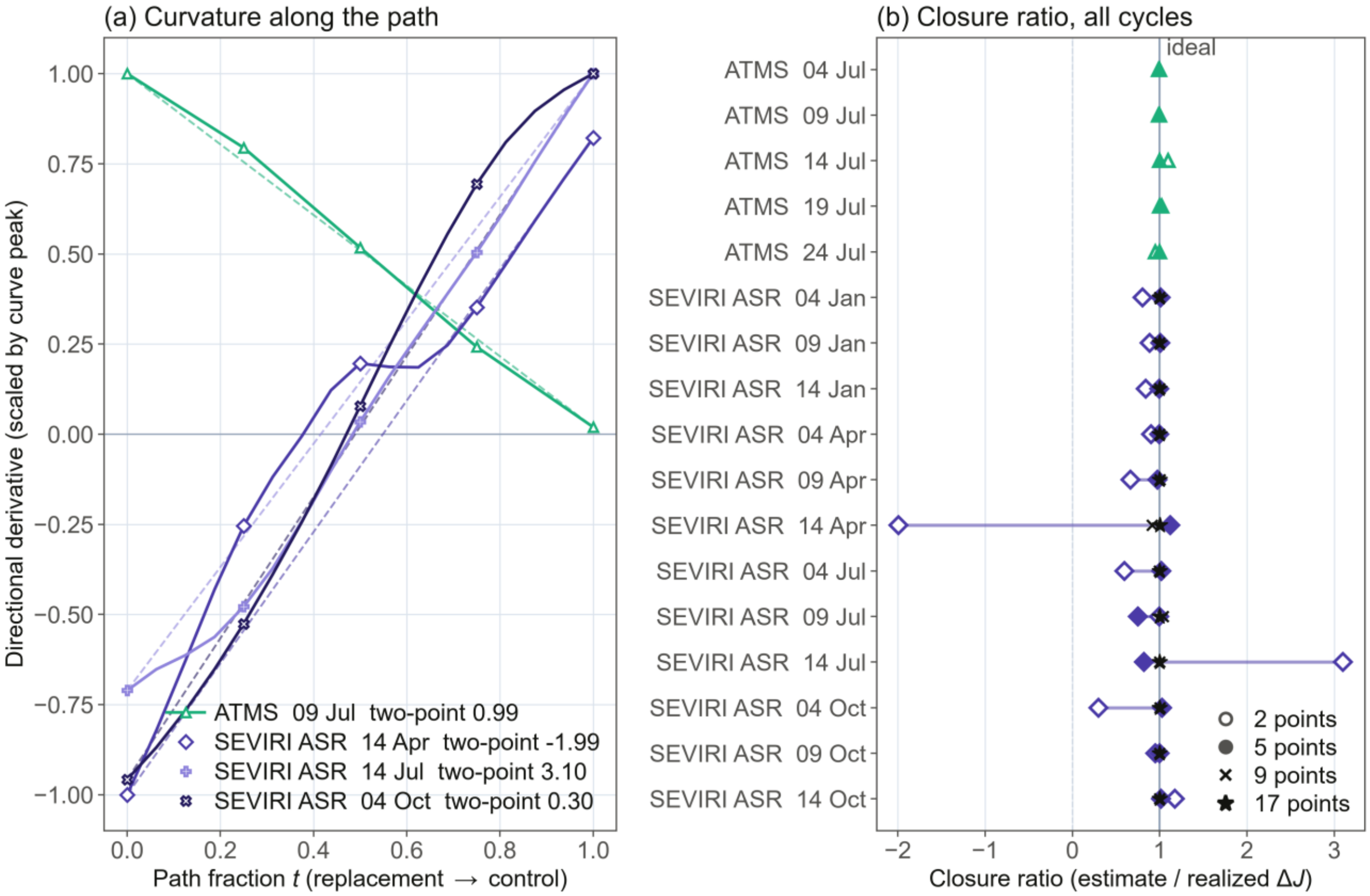

Figure 3. Diagnostic path integration. (a) Directional derivatives for four representative cases, each divided by its peak absolute magnitude. For SEVIRI ASR, lines show the 17-point derivative and markers the five-point values. Dashed chords show the two-endpoint approximation. (b) Two-endpoint (open) and five-point Simpson (filled) closure ratios for all 17 cases. Crosses and stars mark the nine- and seventeen-point ratios of the twelve SEVIRI ASR cases (Table S6). ATMS uses radiosonde verification and SEVIRI ASR uses surface verification. The solid vertical line indicates unit closure; the dashed line marks zero. The sampled cases do not establish a population frequency of quadrature error.

The three five-point ratios outside 0.97–1.05 are all SEVIRI cycles whose realized changes are among the smallest in their month, between the 4th and 10th percentiles of $|\Delta J|$. Two July cases yield 0.75 and 0.82; in one, the two-endpoint ratio was already 0.99. A small realized change does not by itself produce failure: an October cycle of similar magnitude closes at 1.03.

Refining the grid resolves those cases. Repeating the twelve SEVIRI cases with nine and then seventeen equally spaced points brings all twelve to a closure ratio between 0.914 and 1.039 at nine points and between 0.998 and 1.001 at seventeen (Figure 3b; Table S6). The three cases outside 0.97–1.05 at five points converge with the rest: 14 April moves from −1.99 at two points and 1.12 at five to 1.001, 9 July from 0.99 and 0.75 to 0.998, and 14 July from 3.10 and 0.82 to 1.000. Absolute residuals fall monotonically through the refinement sequence in eleven of the twelve cases, by a median factor of 2200 between two and seventeen points and of 111 between five and seventeen. The exception is 9 July, whose two-endpoint errors happened to cancel. The smallest seventeen-point residuals, of order $10^{-9}$, reach the repeated-control differences of the same runs ($2.7 \times 10^{-9}$ to $3.3 \times 10^{-9}$), the numerical floor of the comparison.

The same quadrature was also applied to the combined path, with every source replaced together and the result decomposed by instrument, for the cycles initialized at 00 UTC on 4, 9, 14, and 19 July 2025 under radiosonde verification. The five-point total closes in all four cases, with closure ratios of 0.996–1.000. Within each cycle, the two- and five-point contributions of most instruments differ in the same direction, dominated by radiosondes and aircraft (Table S7). The net difference alternates in sign between cycles and largely cancels when they are pooled. Good closure of the combined five-point total does not establish that each instrument’s five-point contribution is accurate.

Convergence of the residual towards zero under refinement identifies quadrature error, from variation in directional sensitivity along the path, as the source of the two-endpoint discrepancy in these cases. Five-point integration is not itself converged: it leaves residuals about two orders of magnitude larger than seventeen-point integration, and it can be worse than the two-endpoint estimate when the latter benefits from cancellation. The cases remain a prespecified sample of SEVIRI cycles under surface verification.

## 3.4 Innovation Amplitude and Individual Contributions

Median innovation root-mean-square amplitudes, taken over channels, cycles, and evaluation series, range from 0.214 for AMSU-A to 0.588 for SEVIRI ASR in normalized units (Figure 2b; Table S2). Median signed means have absolute values no greater than 0.033. These results indicate small median biases and broadly comparable normalized endpoint separations, so instrument differences in impact cannot be inferred from innovation amplitude alone.

The scatter diagnostics contain 45,599,361 increment–impact pairs from the four radiosonde-verification evaluations (Figure S2; Table S8), each recording one element’s contribution to the combined verification metric. The 99th percentile of absolute contribution ranges from $1.97 \times 10^{-4}$ for radiosondes to $3.66 \times 10^{-8}$ for AVHRR, spanning more than three orders of magnitude. Radiosonde and aircraft elements can therefore have much larger individual contributions than satellite elements even when normalized increments are comparable.

Satellite volume contributes to aggregate impact, but positive and negative contributions can cancel. In the stored scatter diagnostics, detrimental fractions are approximately 29–36% for satellites and 45–47% for conventional sources. These fractions concern individual stored elements, not the fraction of cycles with detrimental total impact.

## 3.5 Instrument Impacts Across Verification Networks

Figure 4 and Table 4 show combined-path attribution normalized by each cycle’s control error. Aircraft, radiosonde, and surface observations have the largest pooled magnitudes, at −0.1667, −0.1004, and −0.0898, respectively. Each conventional source has its largest magnitude when verified against its own network. Excluding these diagonal terms reduces the corresponding magnitudes to −0.0636, −0.0461, and −0.0326. This change reduces the largest-to-smallest pooled magnitude spread from approximately 80-fold to 30-fold, while retaining differences in the target sets entering each average.

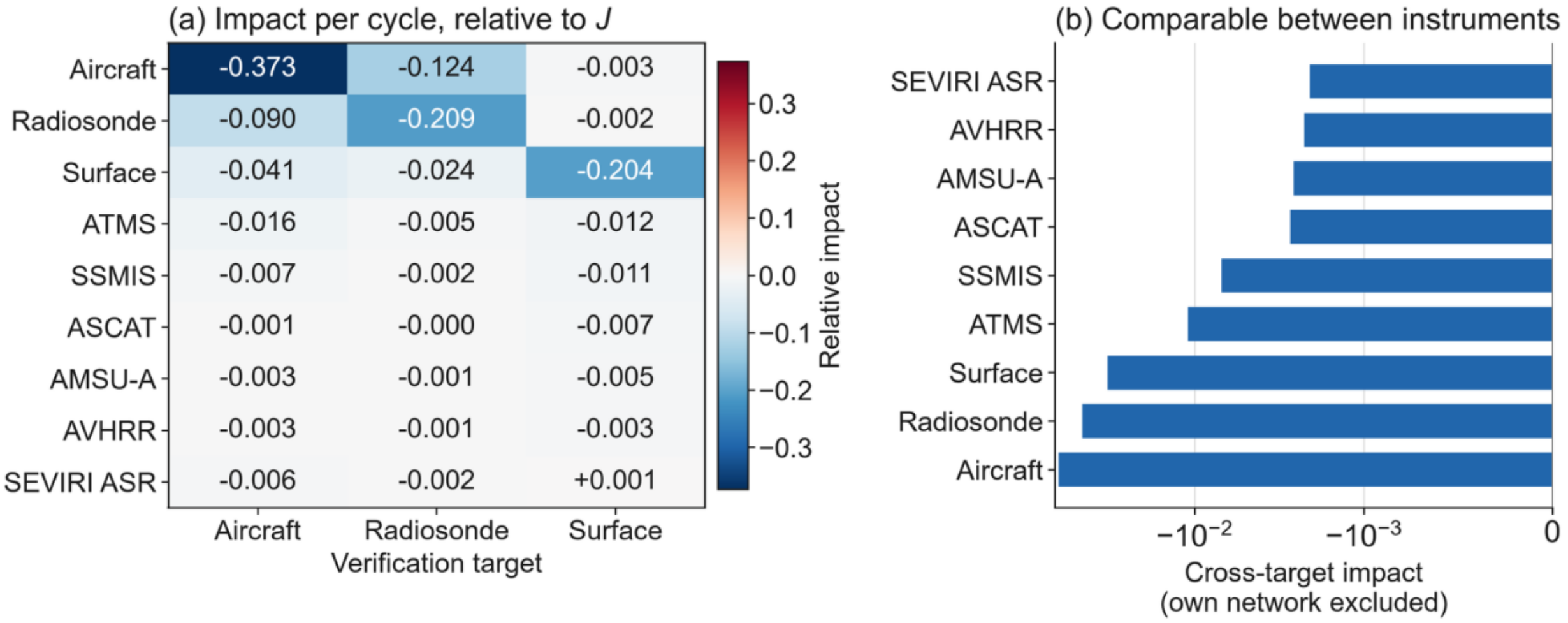

Figure 4. Combined-path instrument impacts. (a) Source contributions relative to control error for aircraft, radiosonde, and surface verification. (b) Cross-network summaries exclude a conventional source’s own verification network; all three target networks enter the satellite summaries. Negative values indicate beneficial attribution. Displayed values are rounded; the corresponding numerical summaries are in Table 4.

Table 4. Combined-path instrument attribution relative to control error. Negative values indicate beneficial attribution. Cycle ratios are averaged equally within months and months equally within networks. Cross-network means exclude the diagonal for conventional sources; satellite means retain all three targets.

| Source | Aircraft | Radiosonde | Surface | Pooled | Cross-network |
| --- | --- | --- | --- | --- | --- |
| Aircraft | −0.3729 | −0.1241 | −0.0030 | −0.1667 | −0.0636 |
| Radiosonde | −0.0903 | −0.2088 | −0.0020 | −0.1004 | −0.0461 |
| Surface obs | −0.0408 | −0.0245 | −0.2043 | −0.0898 | −0.0326 |
| ATMS | −0.0155 | −0.0053 | −0.0121 | −0.0110 | −0.0110 |
| SSMIS | −0.0071 | −0.0024 | −0.0114 | −0.0070 | −0.0070 |
| ASCAT | −0.0008 | −0.0003 | −0.0071 | −0.0027 | −0.0027 |
| AMSU-A | −0.0026 | −0.0006 | −0.0046 | −0.0026 | −0.0026 |
| AVHRR | −0.0025 | −0.0012 | −0.0031 | −0.0023 | −0.0023 |
| SEVIRI ASR | −0.0056 | −0.0017 | +0.0010 | −0.0021 | −0.0021 |

Reported pointwise 95% block-bootstrap intervals are [+0.00062, +0.00140] for SEVIRI–surface, [−0.00124, +0.00007] for AMSU-A–radiosonde, and [−0.00058, +0.00002] for ASCAT–radiosonde. The other 24 source–network intervals exclude zero on the beneficial side.

Under the baseline sampling design, ATMS has the largest satellite magnitude for each verification network: −0.0155 for aircraft, −0.0053 for radiosonde, and −0.0121 for surface verification. Its aircraft-target magnitude is about three times its radiosonde-target magnitude. SSMIS is close to ATMS for surface verification (−0.0114) but has smaller upper-air contributions. These dimensionless fractions facilitate comparisons of relative effect size; the underlying networks still measure different combinations of variables, levels, and locations.

The reported pointwise bootstrap intervals exclude zero on the beneficial side for 24 of the 27 source–network means. SEVIRI ASR is detrimental for surface verification, with mean +0.0010 and interval [+0.00062, +0.00140]. Its monthly mean is positive in all four months, and 147 of 230 cycle contributions are positive. AMSU-A and ASCAT under radiosonde verification are inconclusive, with means of −0.00057 and −0.00027. A beneficial pooled satellite mean therefore does not imply benefit for every target or every cycle.

Matched replacement tests the SEVIRI surface-verification result directly on the sampled rows (Table 5). Removing SEVIRI increments lowers mean surface error in every evaluated month. The 95% block-bootstrap intervals exclude zero in each month. The four-month mean is +0.21% [0.17%, 0.25%]. Positive changes occur in 64–86% of cycles, so the monthly consistency does not imply universal cycle-level detriment.

Table 5. Conditional SEVIRI ASR background replacement under surface verification. Positive $\Delta J/J$ means replacing the sampled increments lowers error. Confidence intervals are 95% circular block-bootstrap intervals with blocks of ten consecutive scored cycles, nominally five days; they remain entirely positive in every month under independent-cycle resampling and under 2, 3, and 7 day blocks. The final row averages monthly means equally.

| Month | Cycles | $\Delta J / J$ (mean) | 95% CI | $\Delta J > 0$ in |
| --- | --- | --- | --- | --- |
| January | 58 | +0.31% | [+0.20%, +0.41%] | 86% of cycles |
| April | 56 | +0.18% | [+0.13%, +0.23%] | 86% of cycles |
| July | 58 | +0.14% | [+0.08%, +0.20%] | 64% of cycles |
| October | 58 | +0.21% | [+0.13%, +0.27%] | 78% of cycles |
| Four months | 230 | +0.21% | [+0.17%, +0.25%] | — |

The conditional mean is approximately twice the +0.10% combined-path attribution. Monthly combined-path values are approximately +0.22%, +0.06%, +0.02%, and +0.11%, respectively. The comparison indicates sensitivity to the reference path: combined attribution allocates a change in which all sources move together, whereas conditional replacement changes SEVIRI while other observations remain at their control values. Interactions with the other inputs are a plausible explanation.

## 3.6 Channel Structure

Pooled ATMS channel means contain contributions of both signs (Figure S3). Across the satellite systems, 22 channels have positive pooled means: six ATMS, eight SSMIS, five AMSU-A, and three SEVIRI ASR channels. AVHRR and ASCAT have no positive pooled channel means. These are descriptive signs, not significance classifications. The ranking comparison in section 3.7 tests sensitivity to aggregation only; individual channel contributions were not assessed for quadrature convergence.

Resolving ATMS impact by target variable and pressure level reveals substantial compensation (Figure 5). For radiosonde verification, 15 of 22 channels have beneficial dewpoint contributions at 700–400 hPa, while 12 channels have detrimental zonal-wind contributions at 10–30 hPa. The remaining channel–level patterns are described in Text S1, and maps of the sampled contributions are shown in Figure S4.

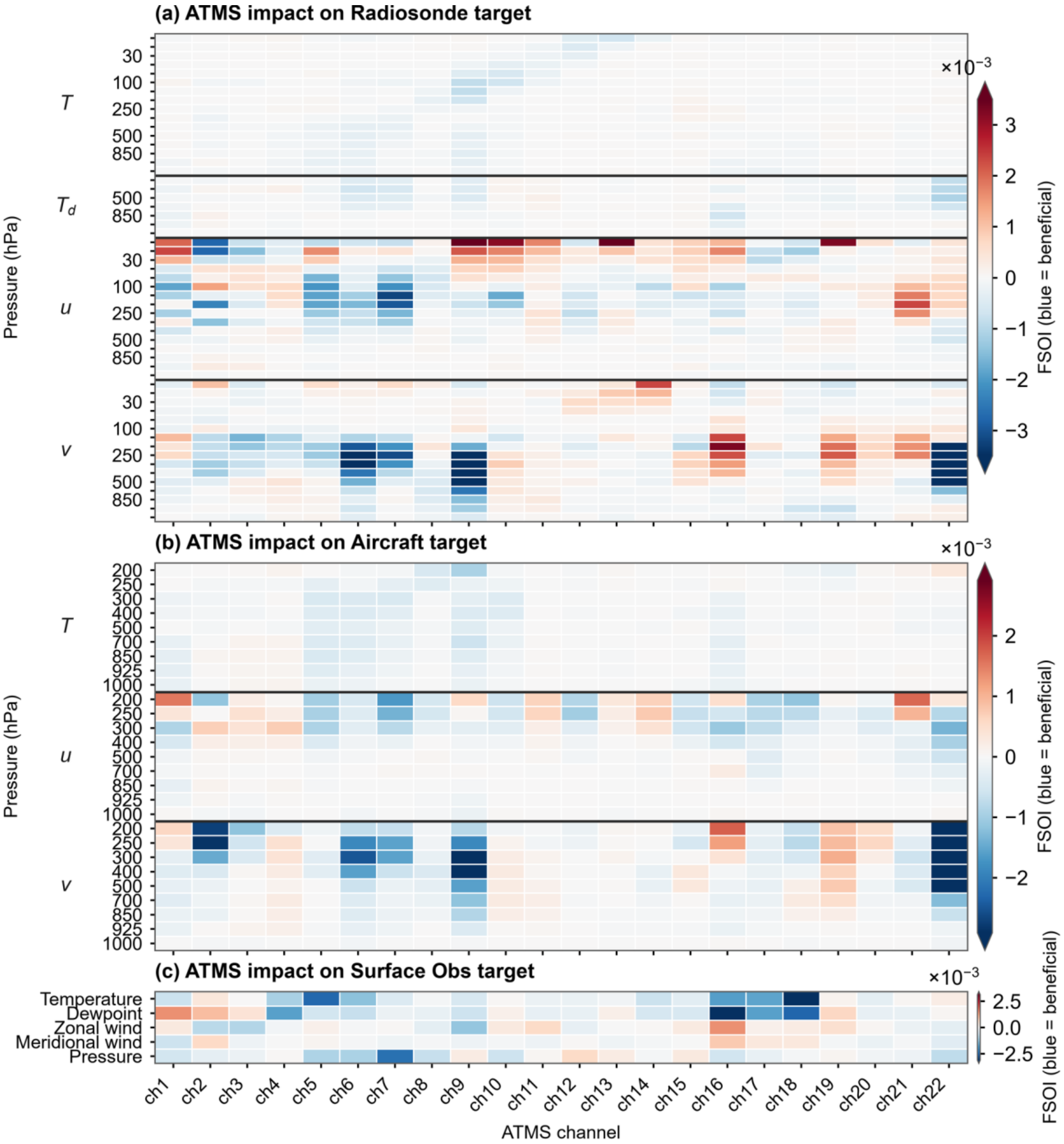

Figure 5. ATMS channel contributions by verification variable and level. Radiosonde (a) and aircraft (b) panels resolve pressure levels; the surface panel (c) resolves variables. Blue denotes beneficial attribution and red detrimental attribution. Panels use different scales, so color intensities are comparable within each panel. Only the retained verification groups are represented. These descriptive channel patterns identify hypotheses for controlled experiments.

## 3.7 Sensitivity to Row Sampling and Population Scaling

Because the sampled rows define the intervention, the July evaluation was repeated for each verification network with three additional independent row samples and with every satellite sampling cap halved and doubled. Across the independent samples, no instrument total changes sign, the verifying network remains the largest source, and conventional totals vary by less than 0.25%. ATMS ranks first among the satellite instruments under aircraft and surface verification in every run, whereas under radiosonde verification, where its July total is positive except with doubled caps, SSMIS or ASCAT ranks first (Table S10). Changing the cap alters conventional totals by less than 0.7%, whereas the ATMS, SSMIS, and SEVIRI ASR totals become more beneficial as more rows are replaced: halving and doubling the caps scale the ATMS and SSMIS totals by 0.58–0.81 and 1.15–1.44 under aircraft and surface verification, and four satellite totals smaller than 0.003 in magnitude change sign. Absolute satellite totals, and the signs of the smallest, are therefore specific to the sampling design. The comparisons that follow use identical sampled rows and test only the aggregation formula.

Channel rankings were recomputed on identical sampled rows using Horvitz–Thompson totals, uniform N/n expansion, raw sampled totals, and per-valid-value means (Table S9). Across instruments, the median Spearman correlations with the Horvitz–Thompson ranking are 0.985–1.000 for raw totals, 0.979–1.000 for per-value means, and 1.000 for uniform expansion. The lowest network–instrument correlation, 0.50 for AVHRR under surface verification, reflects a single exchange among three channels. The three most beneficial channels coincide in 17 or 18 of the 18 network–instrument comparisons under each scaling.

Across 225 satellite channel–network entries, six signs differ for raw totals, one for uniform expansion, and 10 for per-value means relative to Horvitz–Thompson totals. The affected channels have magnitudes no greater than 3.4% of their instrument’s strongest channel under raw totals or 10.7% under per-value means. These results support the stability of the strongest channel rankings under the tested aggregation formulas; the expanded values are summaries of the sampled replacement paths (section 2.4).

## 3.8 Structural Denial and Background Replacement

Aircraft structural denial and background replacement are compared over 58 paired July cycles (Table 6). Control errors from the two separately executed runs differ by at most $8.7 \times 10^{-9}$, a cross-run difference rather than a repeated-control discrepancy. Both interventions indicate beneficial aircraft contributions in every paired cycle. Mean realized changes are −0.0215 for structural denial and −0.0187 for background replacement, corresponding to mean relative changes of −10.0% and −8.6%, respectively.

Table 6. Aircraft structural denial and background replacement under radiosonde verification in July. Both interventions use the same aircraft census.

| Quantity, 58 paired cycles | Structural denial | Background replacement |
| --- | --- | --- |
| Mean $\Delta J$ | −0.0215 | −0.0187 |
| Mean $\Delta J / J$ | −10.0% | −8.6% |
| Same sign as the other intervention | 58 of 58 cycles | — |

The ratio of mean effect magnitudes is 1.15, with a 95% block-bootstrap interval of 0.94–1.44. Structural denial has the larger magnitude in 62% of cycles.

Removing a graph node eliminates its value and its representational support, whereas background replacement retains the node with a model-consistent value, which can explain why the interventions differ. The interval includes unity and the experiment covers one source in one month.

# 4 Discussion

## 4.1 What the Validation Establishes

The evaluation separates three questions that are often conflated: whether local gradients are numerically accurate, whether their integration approximates a defined finite change, and whether that change represents the observing-system intervention of interest. Directional tests address the first question. Combined and conditional replacement address the second. Structural denial demonstrates why the third requires a separate experiment. Path convergence answers part of the second question numerically. Because equation (2) is an identity for the chosen endpoints, quadrature that reproduces $\Delta J$ confirms numerical consistency; it does not show that the reference input represents the value of the observations, and the allocation of $\Delta J$ among components remains specific to the reference input and the straight-line path.

Combined closure is strong under the fixed verification rules, with complete observed sign agreement and monthly median ratios close to one. Individual-source closure is less accurate, so good combined closure does not guarantee that the attribution of any single instrument is accurate; combined attribution and conditional replacement follow different paths through input space and define different interventions. Likewise, closure of the five-point combined total does not establish the accuracy of each five-point component (section 3.3). The path experiments identify quadrature error as the source of the tested residuals, since refinement drives them towards zero, while also showing that five points can be worse than two when the two-endpoint estimate benefits from cancellation.

Fixing target-group membership and weighting rules makes comparisons within a network more interpretable, consistent with the strong dependence of observation impact on the verification metric reported by Necker et al. (2018). The present experiments do not isolate the influence of metric design from that of endpoint construction or other implementation choices. Nor do they eliminate differences in geographic support among cycles or make the three network objectives identical. The resulting attribution remains conditional on the selected verification design.

## 4.2 Implications for Model Development

Conventional observations dominate the pooled attribution magnitudes, with substantial diagonal source–target contributions. Cross-network summaries reduce this emphasis but cannot completely remove differences in network coverage and predictands. Observation-space verification at future times is not equivalent to directly reusing the same measurement as both input and target; nevertheless, shared networks, locations, and correlated errors can influence these comparisons.

The detrimental SEVIRI contribution to surface verification is supported by both combined attribution and conditional replacement. It identifies a model-development question about the use of those increments under that objective. It does not identify whether the source is observational error, background error, model calibration, or learned interaction with other inputs. Similarly, channel–variable–level patterns motivate targeted tests rather than immediate channel rejection.

Input attribution should also be distinguished from training-loss weighting. FSOI measures the contribution of an input increment to a chosen forecast error, whereas a training weight changes the optimization pressure associated with an output target. A source can be valuable as an input without its target loss requiring greater weight. Any weighting scheme motivated by these diagnostics should be evaluated through controlled fine-tuning or retraining and independent verification.

## 4.3 Limits of Generalization

The evaluation uses one checkpoint, a 12 h lead, and sampled months. It does not quantify sensitivity to model initialization, retraining, longer leads, or other years; adjoint-based impacts are known to change with forecast length (Privé et al., 2021).

Seventeen path cases cannot characterize seasonal or source-wide quadrature error. Source sampling limits the direct intervention estimand to the changed rows. Expanded satellite totals depend on the sampling cap (section 3.7).

The network metrics differ in physical variables, pressure levels, locations, and density. A common-support experiment would be required to isolate these contributions to target dependence. Aircraft verification below cruise levels is regionally concentrated, and the spatial diagnostics use sampled contributions. Channel selection and assessment use the same months and checkpoint, so the reported patterns remain exploratory. Blocks of 3 and 7 days leave all classifications unchanged, whereas shorter blocks classify the two inconclusive means as beneficial. The reported intervals are pointwise.

# 5 Conclusions

We evaluated gradient-based observation impact in OCELOT using fixed verification rules and matched input experiments. Directional finite differences support local gradient accuracy in the tested configurations. Combined background replacement yields complete sign agreement across 694 network–cycle evaluations and monthly median closure ratios of 0.974–1.017. Individual-source replacement has wider departures, with monthly median ratios of 0.823–0.991 and sign agreement of 89.5–100%.

Five-point path integration brings 14 of 17 diagnostic cases within ratios of 0.97–1.05, and refinement to seventeen points brings all twelve re-evaluated cases to 0.998–1.001, identifying quadrature error as the source in these cases. The result is case-specific and does not establish how often quadrature error matters across all sources and cycles. Aircraft structural denial produces a larger mean effect than background replacement in the July comparison (ratio 1.15), although its interval includes unity, illustrating that increment attribution and instrument removal are distinct quantities.

Under the baseline sampling design, conventional sources have the largest pooled attribution magnitudes, and ATMS has the largest satellite attribution magnitude under each verification network. Pointwise intervals indicate beneficial mean attribution for 24 of 27 source–network combinations. SEVIRI ASR is detrimental under surface verification, where replacing its sampled increments lowers mean error by 0.21%, while AMSU-A and ASCAT under radiosonde verification are inconclusive. Channel diagnostics reveal compensating signs within otherwise beneficial instruments, and the strongest channel rankings are stable across the tested scaling choices.

These findings support FSOI as a conditional diagnostic for understanding model behavior and selecting controlled experiments. Scientific interpretation requires an explicit metric, reference endpoint, source sample, and aggregation rule. Decisions about observation rejection or loss weighting require additional intervention and retraining evidence beyond the attribution itself.

# Open Research

The OCELOT and FSOI code used in this study is openly available on the main branch of the OCELOT repository, https://github.com/NOAA-EMC/ocelot, in the directory gnn_model/FSOI (Gholoubi, 2026), under the GNU Lesser General Public License v2.1. The model code of the v1.0 baseline is tagged ocelot-v1.0 in the same repository. The observations are National Centers for Environmental Prediction (NCEP) Global Data Assimilation System observation files in BUFR format, converted for model input with the data-preparation tools in the same repository.

# Acknowledgments

This work was supported by the National Oceanic and Atmospheric Administration (NOAA). Computational resources were provided by the NOAA HPC system Ursa.

# Supporting Information for Validating Gradient-Based Observation Impact in an Observation-Driven Neural Weather Model

Azadeh Gholoubi, Daniel Holdaway, Andrew Collard, and Daryl Kleist

## Contents

Tables S1–S11 provide the cycle-inventory, innovation, directional-error, combined-closure, path-integration, path-convergence, combined-path decomposition, sample-level, scaling, row-sampling, and computational-cost diagnostics. Figures S1–S4 provide the cycle-level distribution of validation errors, the innovation–impact distributions, pooled channel signs, and the geographic distribution of sampled contributions. Text S1 describes the ATMS channel patterns by verification variable and level. These materials accompany the main manuscript.

**Text S1. ATMS channel patterns by verification variable and level.** In the radiosonde diagnostic (Figure 5a of the main text), the net zonal-wind contribution at 100–300 hPa is beneficial, and channels 16 and 19 have detrimental meridional-wind contributions at 150–300 hPa; both channels also show detriment in aircraft verification. Aircraft meridional-wind impacts are concentrated at 200–500 hPa, with beneficial contributions from channels 22, 9, 2, and 6. For aircraft zonal wind at 200–300 hPa, channels 5–8 are beneficial and channels 1, 3, and 4 are detrimental. For surface verification, channels 16–18 are beneficial for temperature and dewpoint, whereas channels 1–2 have detrimental dewpoint contributions. Individual channel contributions were not assessed for quadrature convergence, so these patterns identify channel–target combinations for controlled testing rather than established effects.

Table S1. Cycle inventory by verification network and month. Attempted counts every initialization time requested in the evaluation series, every 12 h from 12 UTC on the first day to 00 UTC on the last day of each month; the coverage column counts initialization times at which a retained variable–level group fails the eligibility criteria of section 2.3; the next column counts additional exclusions applied after that screening, namely 12 UTC on the first day of the month, whose background window precedes the month's extracted observations (section 2.1). The two categories overlap only for radiosonde verification in January, where the 12 UTC initialization time on 1 January already fails the coverage criteria and is counted once under coverage, which is why eleven rather than twelve first-of-month cycles are removed across the twelve evaluation series. Columns sum to 714 attempted and 694 scored.

| Verification network | Month | Attempted | Excluded: coverage | First of month | Scored |
| --- | --- | --- | --- | --- | --- |
| Aircraft | January | 60 | 1 | 1 | 58 |
| Aircraft | April | 58 | 0 | 1 | 57 |
| Aircraft | July | 60 | 0 | 1 | 59 |
| Aircraft | October | 60 | 1 | 1 | 58 |
| Radiosonde | January | 60 | 2 | 0 | 58 |
| Radiosonde | April | 58 | 2 | 1 | 55 |
| Radiosonde | July | 60 | 1 | 1 | 58 |
| Radiosonde | October | 60 | 2 | 1 | 57 |
| Surface | January | 60 | 0 | 1 | 59 |
| Surface | April | 58 | 0 | 1 | 57 |
| Surface | July | 60 | 0 | 1 | 59 |
| Surface | October | 60 | 0 | 1 | 59 |

Table S2. Background innovation diagnostics. Innovation RMS, the primary endpoint-separation diagnostic, and the signed mean are in normalized training units. Each statistic is computed for each channel and cycle, and the table gives its median over channels, cycles, and the 12 seasonal evaluation series. Normalized RMSE divides the per-channel, per-cycle innovation RMS by the observed range (maximum minus minimum) of that channel’s values in the same cycle and is a secondary, descriptive diagnostic. Entries flagged as missing are excluded for every source. The aggregation differs from the stored scatter summaries in Table S8.

| Instrument | Innovation RMS ($\sigma$) | Mean ($\sigma$) | Normalized RMSE |
| --- | --- | --- | --- |
| AMSU-A | 0.214 | +0.003 | 4.4% |
| ATMS | 0.258 | −0.005 | 3.1% |
| AVHRR | 0.327 | +0.020 | 5.3% |
| SSMIS | 0.332 | +0.014 | 5.7% |
| Radiosonde | 0.390 | −0.007 | 6.3% |
| Surface | 0.404 | +0.015 | 5.1% |
| Aircraft | 0.444 | −0.015 | 5.5% |
| ASCAT | 0.497 | +0.015 | 5.9% |
| SEVIRI ASR | 0.588 | −0.033 | 8.7% |

Table S3. Distribution of the scale-free directional error by verification metric and perturbation size, for directions restricted to the entries that enter the attribution sums. The scale-free error is the absolute difference between the automatic-differentiation and finite-difference directional derivatives, divided by the root-mean-square directional derivative of the same instrument–cycle combination, which avoids dividing by a single near-zero value. The final column counts trials whose ordinary relative error exceeds 5%: 20 in total, of which 15 occur at $\varepsilon = 0.03$ and two also exceed 5% on the scale-free measure, with a maximum of 14%.

| Metric | Direction support | $\varepsilon$ | Trials | Median | 90th | 99th | Max | Rel. err > 5% |
| --- | --- | --- | --- | --- | --- | --- | --- | --- |
| Aircraft | attributed entries | 0.003 | 135 | 0.04% | 0.17% | 0.41% | 0.55% | 1 |
| Aircraft | attributed entries | 0.01 | 135 | 0.03% | 0.13% | 0.29% | 0.67% | 3 |
| Aircraft | attributed entries | 0.03 | 135 | 0.14% | 1.10% | 2.42% | 6.33% | 6 |
| Radiosonde | attributed entries | 0.003 | 90 | 0.07% | 0.22% | 0.78% | 1.94% | 0 |
| Radiosonde | attributed entries | 0.01 | 90 | 0.03% | 0.18% | 0.51% | 1.64% | 0 |
| Radiosonde | attributed entries | 0.03 | 90 | 0.15% | 0.73% | 4.06% | 14.34% | 3 |
| Surface | attributed entries | 0.003 | 135 | 0.04% | 0.16% | 0.32% | 1.15% | 0 |
| Surface | attributed entries | 0.01 | 135 | 0.03% | 0.16% | 0.49% | 0.78% | 1 |
| Surface | attributed entries | 0.03 | 135 | 0.17% | 1.17% | 3.96% | 4.37% | 6 |

Table S4. Combined background-replacement closure. Ranges describe the four monthly medians, not individual-cycle bounds. The 694 network–cycle evaluations all have matching estimated and realized signs.

| Verification network | Median closure ratio (range over months) | Sign agreement | Median relative closure error |
| --- | --- | --- | --- |
| Aircraft | 0.974 – 0.989 | 100% | 1.6 – 2.8% |
| Radiosonde | 0.995 – 1.017 | 100% | 2.7 – 3.5% |
| Surface | 0.982 – 1.012 | 100% | 2.2 – 2.9% |

Table S5. Two-endpoint and five-point closure for the 17 path-integration cases. ATMS cases use radiosonde verification and SEVIRI ASR cases use surface verification; cycles were fixed in advance by index. $\Delta J$ is the control-minus-replacement change in J, in the units of the respective metric; $\rho$ is the closure ratio, and residuals are absolute differences between estimated and realized changes. The residual reduction is one minus the ratio of five-point to two-point residuals, computed from unrounded values. Signal thresholds are $3.3 \times 10^{-9}$ for ATMS and $1.0 \times 10^{-8}$ to $2.3 \times 10^{-8}$ for SEVIRI ASR.

| Instrument | Cycle (UTC) | $\Delta J$ | $\rho$, two-point | $\rho$, five-point | $\lvert I - \Delta J \rvert$, two-point | $\lvert I - \Delta J \rvert$, five-point | Residual reduction |
| --- | --- | --- | --- | --- | --- | --- | --- |
| ATMS | 2025-07-04 00 | $1.88 \times 10^{-4}$ | 0.985 | 1.000 | $2.79 \times 10^{-6}$ | $5.54 \times 10^{-8}$ | 98.0% |
| ATMS | 2025-07-09 00 | $7.48 \times 10^{-4}$ | 0.986 | 0.999 | $1.04 \times 10^{-5}$ | $4.88 \times 10^{-7}$ | 95.3% |
| ATMS | 2025-07-14 00 | $1.96 \times 10^{-4}$ | 1.096 | 0.998 | $1.87 \times 10^{-5}$ | $3.12 \times 10^{-7}$ | 98.3% |
| ATMS | 2025-07-19 00 | $7.65 \times 10^{-4}$ | 1.024 | 0.998 | $1.83 \times 10^{-5}$ | $1.22 \times 10^{-6}$ | 93.3% |
| ATMS | 2025-07-24 00 | $7.87 \times 10^{-4}$ | 0.949 | 1.000 | $4.03 \times 10^{-5}$ | $1.63 \times 10^{-7}$ | 99.6% |
| SEVIRI ASR | 2025-01-04 00 | $2.45 \times 10^{-3}$ | 0.803 | 1.010 | $4.83 \times 10^{-4}$ | $2.34 \times 10^{-5}$ | 95.1% |
| SEVIRI ASR | 2025-01-09 00 | $3.07 \times 10^{-3}$ | 0.885 | 1.005 | $3.52 \times 10^{-4}$ | $1.68 \times 10^{-5}$ | 95.2% |
| SEVIRI ASR | 2025-01-14 00 | $1.38 \times 10^{-3}$ | 0.842 | 0.996 | $2.18 \times 10^{-4}$ | $6.12 \times 10^{-6}$ | 97.2% |
| SEVIRI ASR | 2025-04-04 00 | $3.07 \times 10^{-3}$ | 0.901 | 0.994 | $3.03 \times 10^{-4}$ | $1.97 \times 10^{-5}$ | 93.5% |
| SEVIRI ASR | 2025-04-09 00 | $1.21 \times 10^{-3}$ | 0.663 | 0.975 | $4.07 \times 10^{-4}$ | $3.01 \times 10^{-5}$ | 92.6% |
| SEVIRI ASR | 2025-04-14 00 | $7.89 \times 10^{-5}$ | −1.993 | 1.121 | $2.36 \times 10^{-4}$ | $9.54 \times 10^{-6}$ | 96.0% |
| SEVIRI ASR | 2025-07-04 00 | $8.81 \times 10^{-4}$ | 0.595 | 1.020 | $3.57 \times 10^{-4}$ | $1.77 \times 10^{-5}$ | 95.1% |
| SEVIRI ASR | 2025-07-09 00 | $1.62 \times 10^{-4}$ | 0.994 | 0.751 | $1.01 \times 10^{-6}$ | $4.03 \times 10^{-5}$ | −3879.8% |
| SEVIRI ASR | 2025-07-14 00 | $6.85 \times 10^{-5}$ | 3.100 | 0.821 | $1.44 \times 10^{-4}$ | $1.22 \times 10^{-5}$ | 91.5% |
| SEVIRI ASR | 2025-10-04 00 | $1.73 \times 10^{-4}$ | 0.300 | 1.026 | $1.21 \times 10^{-4}$ | $4.52 \times 10^{-6}$ | 96.3% |
| SEVIRI ASR | 2025-10-09 00 | $2.13 \times 10^{-3}$ | 0.949 | 0.998 | $1.08 \times 10^{-4}$ | $4.49 \times 10^{-6}$ | 95.9% |
| SEVIRI ASR | 2025-10-14 00 | $-7.76 \times 10^{-4}$ | 1.172 | 1.015 | $1.34 \times 10^{-4}$ | $1.20 \times 10^{-5}$ | 91.1% |

Table S6. Convergence of path-integrated FSOI for the twelve SEVIRI ASR cases under surface verification. $\rho$ is the closure ratio at 2, 5, 9 and 17 equally spaced points along the increment path; composite Simpson quadrature is used for every odd grid. Residuals are absolute differences between the estimated and realized changes. All twelve cases lie between 0.998 and 1.001 at seventeen points, and residuals decrease monotonically with refinement in eleven of them; the exception is 9 July, whose two-endpoint residual was already near zero because its errors cancelled.

| Cycle (UTC) | $\Delta J$ | $\rho$, 2 pt | $\rho$, 5 pt | $\rho$, 9 pt | $\rho$, 17 pt | $\lvert I - \Delta J \rvert$, 2 pt | $\lvert I - \Delta J \rvert$, 17 pt |
| --- | --- | --- | --- | --- | --- | --- | --- |
| 2025-01-04 00 | $2.45 \times 10^{-3}$ | 0.803 | 1.010 | 1.000 | 1.000 | $4.83 \times 10^{-4}$ | $1.10 \times 10^{-8}$ |
| 2025-01-09 00 | $3.07 \times 10^{-3}$ | 0.885 | 1.005 | 0.999 | 1.000 | $3.52 \times 10^{-4}$ | $1.77 \times 10^{-7}$ |
| 2025-01-14 00 | $1.38 \times 10^{-3}$ | 0.842 | 0.996 | 1.001 | 1.000 | $2.18 \times 10^{-4}$ | $4.52 \times 10^{-8}$ |
| 2025-04-04 00 | $3.07 \times 10^{-3}$ | 0.901 | 0.994 | 1.001 | 1.000 | $3.03 \times 10^{-4}$ | $1.38 \times 10^{-9}$ |
| 2025-04-09 00 | $1.21 \times 10^{-3}$ | 0.663 | 0.975 | 1.004 | 1.000 | $4.07 \times 10^{-4}$ | $8.94 \times 10^{-8}$ |
| 2025-04-14 00 | $7.89 \times 10^{-5}$ | −1.993 | 1.121 | 0.914 | 1.001 | $2.36 \times 10^{-4}$ | $1.00 \times 10^{-7}$ |
| 2025-07-04 00 | $8.81 \times 10^{-4}$ | 0.595 | 1.020 | 0.996 | 1.000 | $3.57 \times 10^{-4}$ | $2.45 \times 10^{-7}$ |
| 2025-07-09 00 | $1.62 \times 10^{-4}$ | 0.994 | 0.751 | 1.039 | 0.998 | $1.01 \times 10^{-6}$ | $3.20 \times 10^{-7}$ |
| 2025-07-14 00 | $6.85 \times 10^{-5}$ | 3.100 | 0.821 | 0.997 | 1.000 | $1.44 \times 10^{-4}$ | $1.19 \times 10^{-8}$ |
| 2025-10-04 00 | $1.73 \times 10^{-4}$ | 0.300 | 1.026 | 1.002 | 1.001 | $1.21 \times 10^{-4}$ | $8.75 \times 10^{-8}$ |
| 2025-10-09 00 | $2.13 \times 10^{-3}$ | 0.949 | 0.998 | 1.001 | 1.000 | $1.08 \times 10^{-4}$ | $5.32 \times 10^{-8}$ |
| 2025-10-14 00 | $-7.76 \times 10^{-4}$ | 1.172 | 1.015 | 0.998 | 1.000 | $1.34 \times 10^{-4}$ | $2.12 \times 10^{-7}$ |

Table S7. Two-point and five-point contributions of each source along the combined path, for the cycles initialized at 00 UTC on 4, 9, 14, and 19 July 2025 under radiosonde verification. All values are $\times 10^{-3}$ in the units of the radiosonde metric; negative values reduce forecast error. $I_2$ and $I_5$ are means over the four cycles; the remaining columns give $I_2 - I_5$ for each cycle. SSMIS is absent from the 4 July input window. Within a cycle, six to seven of the sources present share the sign of the net difference, which is 74–99% of the sum of the absolute differences; the net difference alternates in sign between cycles.

| Source | $I_2$, mean | $I_5$, mean | 4 Jul | 9 Jul | 14 Jul | 19 Jul |
|---|---|---|---|---|---|---|
| Radiosonde | −31.331 | −30.413 | −1.592 | +1.132 | −4.848 | +1.636 |
| Aircraft | −23.167 | −23.832 | −0.397 | +0.944 | −0.110 | +2.225 |
| Surface obs | −4.612 | −4.612 | +0.025 | +0.326 | −0.466 | +0.112 |
| ATMS | +0.223 | +0.205 | −0.048 | −0.012 | −0.016 | +0.149 |
| SSMIS | −0.046 | −0.208 | — | +0.140 | +0.127 | +0.217 |
| AMSU-A | +0.438 | +0.417 | −0.051 | +0.072 | +0.067 | −0.005 |
| ASCAT | −0.215 | −0.144 | −0.273 | +0.053 | −0.050 | −0.016 |
| SEVIRI ASR | +0.282 | +0.350 | −0.107 | −0.381 | −0.139 | +0.355 |
| AVHRR | −0.046 | −0.054 | +0.007 | +0.008 | +0.004 | +0.010 |

Table S8. Stored increment–impact pairs under radiosonde verification. Pairs come from a random subsample of 200,000 observation elements per cycle and record each element’s contribution to the combined verification metric. Statistics, including the 99th percentiles, use all valid stored rows; the plotted hexbin density in Figure S2 is subsampled. Detrimental fractions concern individual stored contributions, not the fraction of cycles with detrimental total impact.

| Instrument | Stored pairs | RMS | 99th percentile $\lvert \text{FSOI} \rvert$ | Detrimental fraction |
|---|---|---|---|---|
| Radiosonde | 213,799 | 0.557 | $1.97 \times 10^{-4}$ | 0.454 |
| Surface obs | 719,512 | 0.588 | $1.73 \times 10^{-5}$ | 0.471 |
| Aircraft | 816,352 | 0.461 | $3.30 \times 10^{-5}$ | 0.458 |
| AMSU-A | 5,506,706 | 0.366 | $1.13 \times 10^{-6}$ | 0.354 |
| SSMIS | 10,423,032 | 0.547 | $1.14 \times 10^{-6}$ | 0.357 |
| ASCAT | 1,971,691 | 0.499 | $1.60 \times 10^{-6}$ | 0.350 |
| ATMS | 19,972,954 | 0.285 | $5.52 \times 10^{-7}$ | 0.355 |
| SEVIRI ASR | 4,357,808 | 0.589 | $9.85 \times 10^{-7}$ | 0.293 |
| AVHRR | 1,617,507 | 0.437 | $3.66 \times 10^{-8}$ | 0.335 |

Table S9. Channel-ranking sensitivity to the aggregation estimator. Comparisons use identical sampled rows. Within each cycle, channel values are combined across target groups with the fixed group weights, then averaged equally over cycles and months. Spearman correlations with the Horvitz–Thompson ranking are computed for each verification network and instrument; the table gives the range, across the six instruments, of each instrument’s median over the three networks. Per-valid-value means divide a channel’s raw sampled total by its number of valid sampled values without inclusion weights. Sign changes are counted over the 225 satellite channel–network entries. The top-3 column counts the network–instrument comparisons, of 18, in which the three most beneficial channels coincide; the exception under raw totals and per-value means is SSMIS under aircraft verification, where one of the three is exchanged.

| Comparison | Spearman $\rho$ (median over networks; range across instruments) | Sign changes | Top-3 beneficial overlap |
|---|---|---|---|
| HT vs raw total | 0.985 – 1.000 | 6 of 225 | 17 of 18 |
| HT vs N/n uniform | 1.000 | 1 of 225 | 18 of 18 |
| HT vs per-value mean | 0.979 – 1.000 | 10 of 225 | 17 of 18 |

Table S10. Satellite instrument totals in the July sampling-sensitivity runs. Values are combined-path attribution relative to control error ($\times 10^{-3}$), averaged over the scored July cycles, with the rank among the six satellite instruments in parentheses (1 = most beneficial). The baseline uses row-sampling seed 42 and per-cycle caps of 50,000 ATMS rows and 30,000 rows each for AMSU-A, AVHRR, SSMIS, and SEVIRI ASR; ASCAT is not capped, and AMSU-A reports fewer rows than any cap tested. Seeds 1001, 2002, and 3003 use the baseline caps; the cap columns use seed 42 with every cap halved or doubled. In every run, the verifying network is the largest source and conventional totals change by less than 0.7%.

| Verification | Instrument | Seed 42 (baseline) | Seed 1001 | Seed 2002 | Seed 3003 | Caps × 0.5 | Caps × 2 |
| --- | --- | --- | --- | --- | --- | --- | --- |
| Aircraft | ATMS | −7.25 (1) | −7.10 (1) | −7.31 (1) | −7.35 (1) | −4.55 (1) | −10.47 (1) |
| | SSMIS | −2.99 (3) | −2.99 (3) | −2.99 (3) | −3.00 (3) | −1.73 (4) | −4.11 (2) |
| | ASCAT | −1.87 (4) | −1.86 (4) | −1.87 (4) | −1.87 (4) | −1.94 (3) | −1.76 (4) |
| | AMSU-A | +1.76 (6) | +1.76 (6) | +1.75 (6) | +1.76 (6) | +1.84 (6) | +1.69 (6) |
| | AVHRR | −1.58 (5) | −0.72 (5) | −1.00 (5) | −1.08 (5) | −0.23 (5) | −1.18 (5) |
| | SEVIRI ASR | −3.26 (2) | −3.22 (2) | −3.09 (2) | −3.21 (2) | −2.36 (2) | −3.80 (3) |
| Radiosonde | ATMS | +2.25 (5) | +2.03 (5) | +2.12 (5) | +1.78 (5) | +4.06 (6) | −0.69 (2) |
| | SSMIS | −0.55 (2) | −0.66 (1) | −0.79 (1) | −0.88 (1) | +0.06 (3) | −1.62 (1) |
| | ASCAT | −0.60 (1) | −0.61 (2) | −0.61 (3) | −0.61 (2) | −0.63 (1) | −0.60 (3) |
| | AMSU-A | +3.92 (6) | +3.92 (6) | +3.92 (6) | +3.91 (6) | +4.05 (5) | +3.71 (6) |
| | AVHRR | −0.54 (3) | −0.51 (3) | −0.65 (2) | −0.34 (3) | −0.02 (2) | −0.03 (5) |
| | SEVIRI ASR | +0.15 (4) | +0.13 (4) | +0.19 (4) | +0.22 (4) | +0.77 (4) | −0.13 (4) |
| Surface | ATMS | −10.78 (1) | −10.39 (1) | −10.55 (1) | −10.55 (1) | −7.85 (1) | −13.63 (1) |
| | SSMIS | −7.86 (2) | −7.84 (2) | −7.88 (2) | −7.96 (2) | −6.35 (3) | −9.01 (2) |
| | ASCAT | −7.75 (3) | −7.72 (3) | −7.74 (3) | −7.75 (3) | −7.68 (2) | −7.70 (3) |
| | AMSU-A | −3.24 (5) | −3.24 (5) | −3.24 (5) | −3.24 (5) | −3.09 (4) | −3.45 (4) |
| | AVHRR | −3.64 (4) | −3.84 (4) | −3.83 (4) | −3.77 (4) | −3.08 (5) | −3.29 (5) |
| | SEVIRI ASR | +0.20 (6) | +0.23 (6) | +0.12 (6) | +0.09 (6) | +2.41 (6) | −0.93 (6) |

Table S11. Computational cost per forecast cycle on one NVIDIA H100 GPU (single precision, TF32 disabled; PyTorch 2.5.1, CUDA 12.1). Values are median wall times and peak allocated GPU memory over the cycles of 1–5 July 2025 (seven under surface and six under radiosonde verification), with SEVIRI ASR replaced under surface verification and ATMS under radiosonde verification. Path costs add the median interior forward–backward evaluation (0.39 s surface, 0.42 s radiosonde) to the two-endpoint cost for each interior point, because endpoint gradients are reused at $t = 0$ and 1. Combined attribution uses one backward pass per verification level and variable. Times exclude data loading and graph construction.

| Calculation | Time, surface (s) | Time, radiosonde (s) | Memory, surface (GiB) | Memory, radiosonde (GiB) |
| --- | --- | --- | --- | --- |
| Control forecast (forward only) | 0.24 | 0.24 | 7.8 | 7.8 |
| Background generation and decoding | 13.9 | 15.3 | 8.0 | 8.0 |
| Two-endpoint attribution | 0.76 | 0.83 | 19.5 | 23.1 |
| Five-point path | 1.92 | 2.08 | 19.5 | 23.1 |
| Seventeen-point path | 6.56 | 7.10 | 19.5 | 23.1 |
| Combined attribution, all groups | 3.66 | 33.95 | 29.2 | 29.0 |

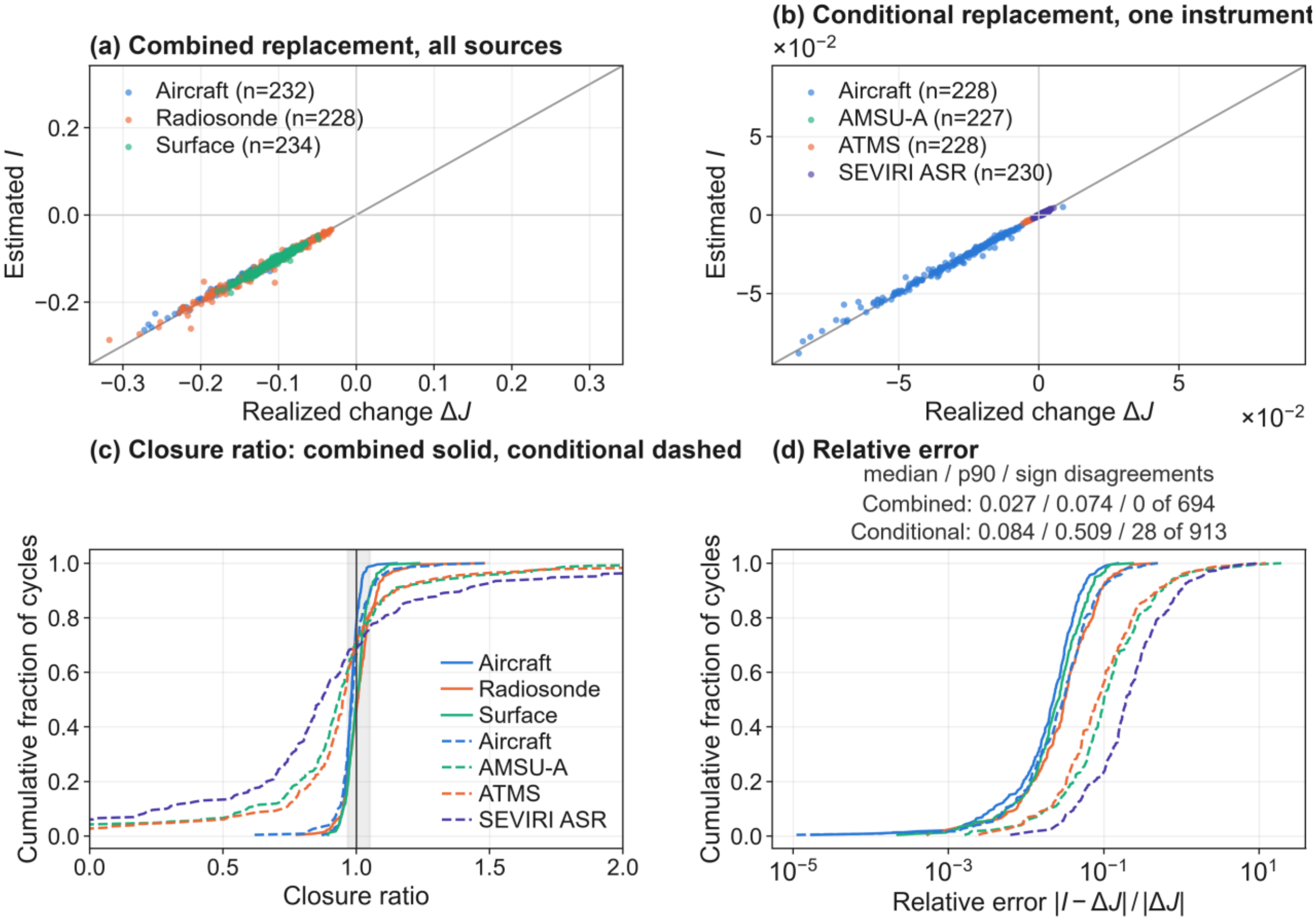

Figure S1. Cycle-level validation errors. (a) Estimated against realized error change for combined background replacement, coloured by verification network, with the one-to-one line. (b) The same for conditional single-instrument replacement, coloured by the denied instrument; note the axis scale. (c) Cumulative distribution of the closure ratio, combined (solid) and conditional (dashed); the shaded band marks 0.97–1.05. The axis is truncated at 0 and 2: all 694 combined cycles lie within that range, whereas 43 of the 913 conditional cycles fall outside it, 28 below zero and 15 above two, comprising 22 SEVIRI ASR, 11 AMSU-A, and 10 ATMS cycles. (d) Cumulative distribution of the relative error $|I - \Delta J| / |\Delta J|$ on a logarithmic axis, with medians, 90th percentiles, and counts of sign disagreement. First-of-month cycles are excluded. No conditional cycle fell below the signal threshold, so none is omitted on that basis.

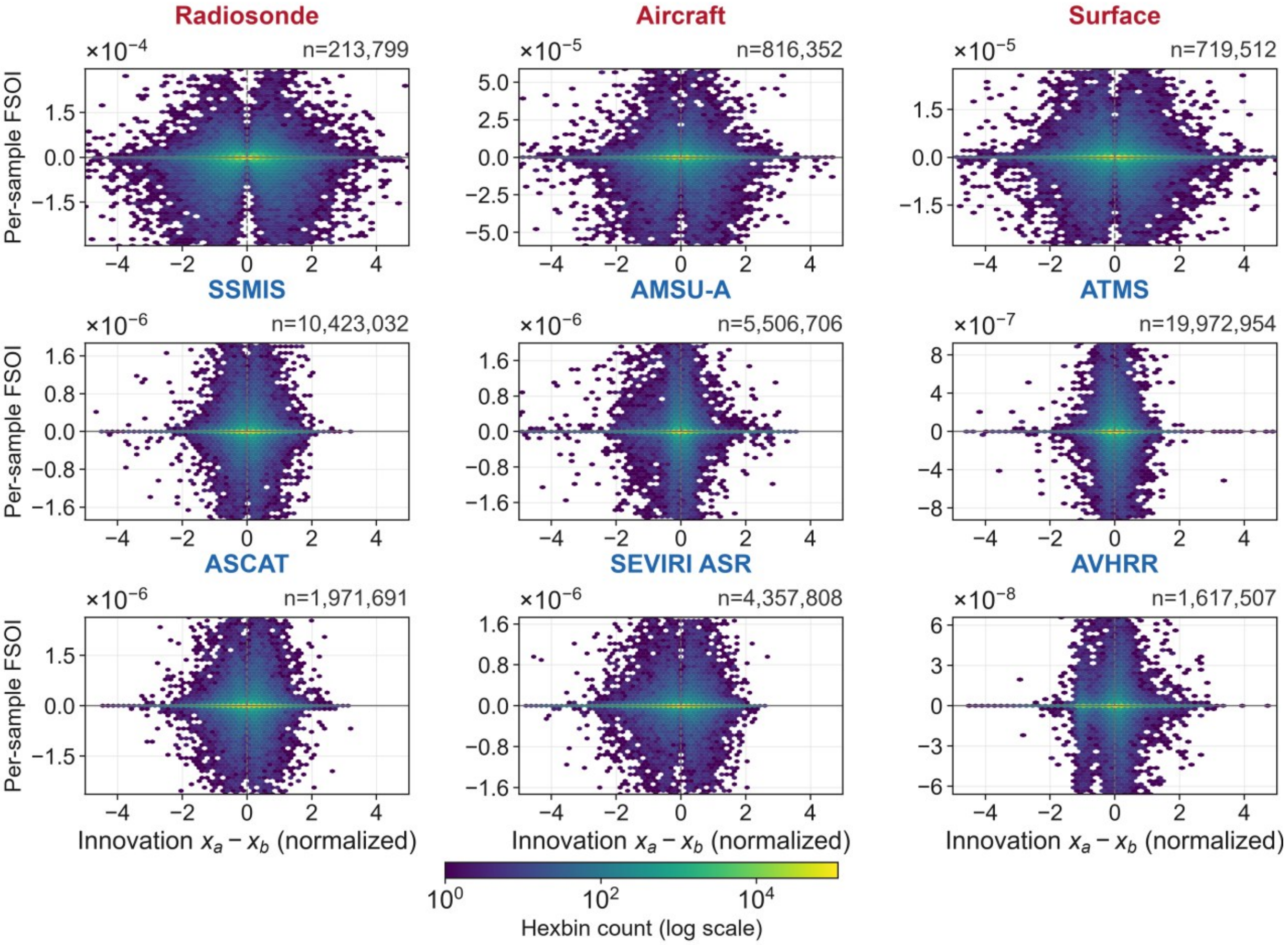

Figure S2. Normalized innovation versus individual stored FSOI contribution to the combined verification metric, by source, under radiosonde verification, pooled across January, April, July, and October 2025. Hexbin colors show sampled display counts on a logarithmic scale. Panel statistics use all valid stored pairs. Panel-specific vertical scales differ by orders of magnitude. Numerical summaries and detrimental fractions are in Table S8.

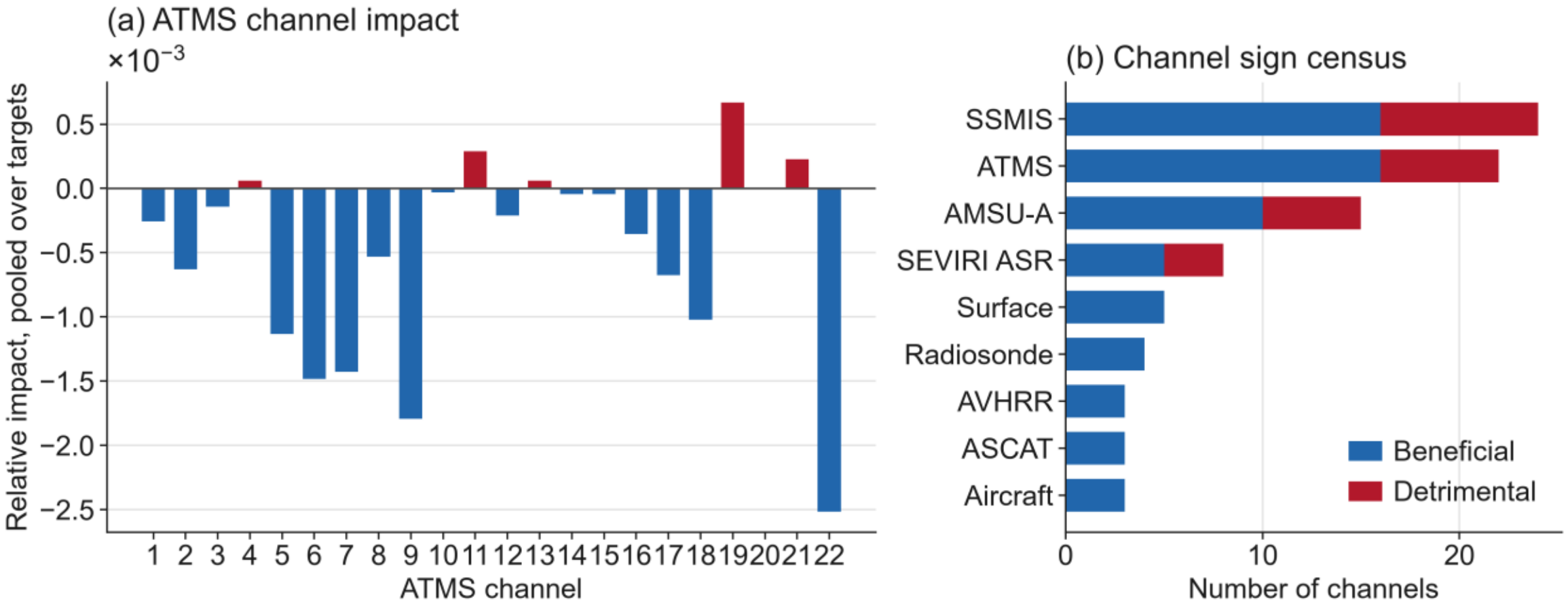

Figure S3. Pooled channel means and descriptive sign counts. (a) ATMS channel impacts relative to control error, averaged across verification networks. (b) Counts of negative and positive pooled channel means for each observing system. Blue indicates a negative mean and red a positive mean; these colors do not encode statistical significance. Channel 20 has a small positive ATMS mean below 0.00001.

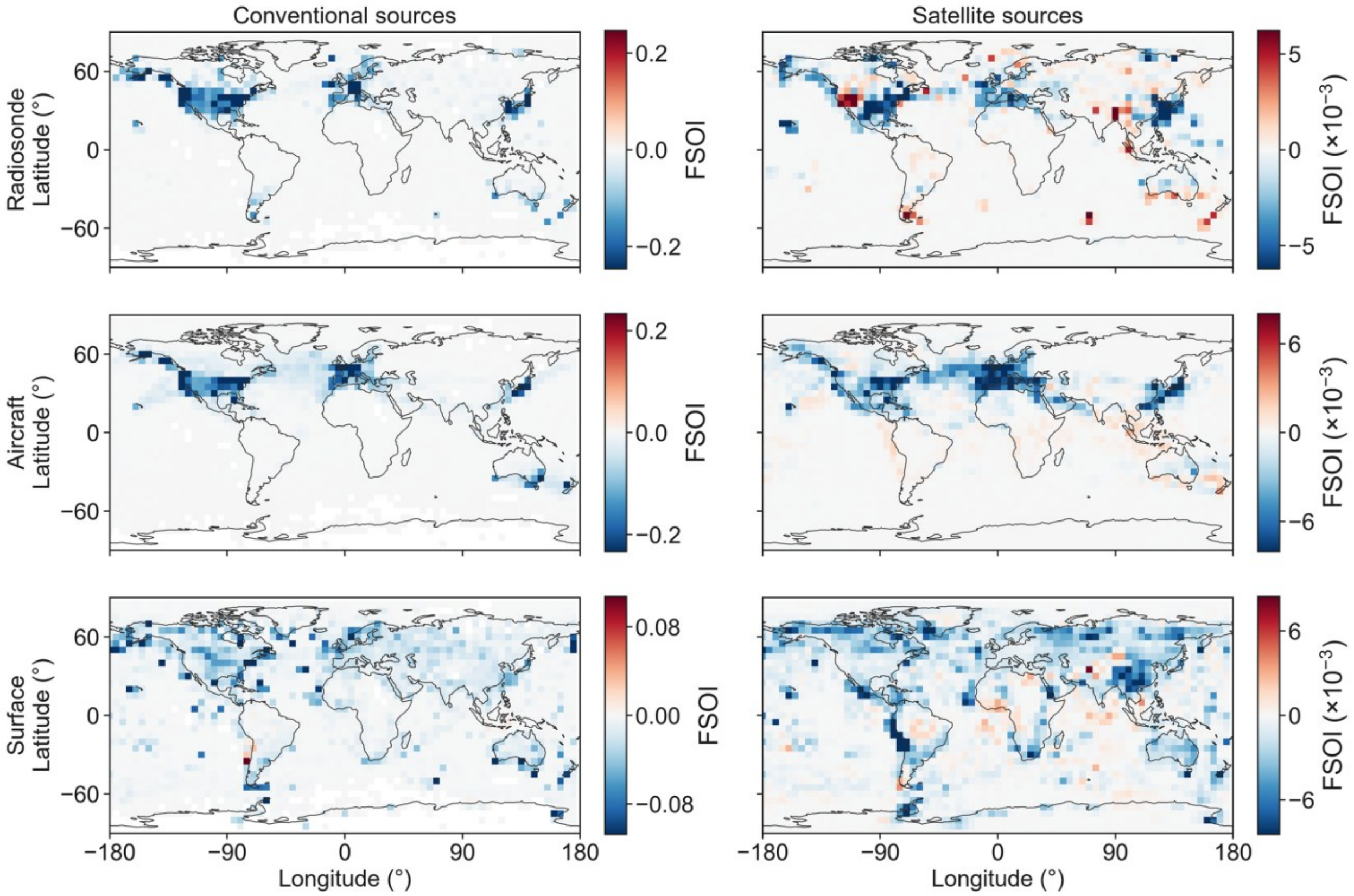

Figure S4. Geographic distribution of sampled observation contributions to the combined verification metric. Contributions are summed on a 5° latitude–longitude grid, without population expansion, for conventional (left) and satellite (right) sources under radiosonde, aircraft, and surface verification. Blue denotes beneficial and red detrimental attribution. Each panel has its own colour scale: the satellite limits are 12 to 40 times finer than the conventional limits of the same row, so the two columns show spatial pattern rather than comparable magnitude. Conventional-source signals are strongest over Northern Hemisphere land and observing corridors, while satellite contributions extend over ocean and the Southern Hemisphere. Because these are sampled diagnostic fields, the patterns reflect sampling as well as sensitivity, and empty cells do not indicate zero observational value.